\documentclass[aps,prd,reprint,superscriptaddress,nofootinbib]{revtex4-2}

\usepackage{amsmath,amssymb}
\usepackage{bm}
\usepackage{xcolor}
\usepackage{hyperref}

\newcommand{\tr}{\mathrm{tr}\,}

\begin{document}

\title{Two-Group Constraints on Composite Higgs Models}

\author{Mohamed M. Anber}
\affiliation{Department of Mathematical Sciences, Durham University,
Durham DH1 3LE, United Kingdom}
\email{Co-corresponding author: mohamed.anber@durham.ac.uk}

\author{Ning Chen}
\affiliation{School of Physics, Nankai University, Tianjin 300071, China}
\email{Co-corresponding author: chenning\_symmetry@nankai.edu.cn}

\author{Da Liu}
\affiliation{School of Physics, Shandong University, Jinan, Shandong 250100, China}
\email{Co-corresponding author: liuda@sdu.edu.cn}

\begin{abstract}
Besides hypercharge, the strong sectors of composite Higgs models carry Abelian symmetries, such as hyperbaryon number, that can be gauged. When such a $U(1)_C$ has mixed anomalies with the flavor symmetry $G$ of the strong sector, $G$ and the magnetic one-form symmetry of the $U(1)_C$ photon combine into a 2-group. A massless photon then requires either that $G$ be spontaneously broken to a subgroup on which the 2-group class vanishes, with the Goldstone bosons carrying the anomaly through a quantized Goldstone-Wilczek coupling, or that the infrared contain gapless $U(1)_C$-charged matter. Because the class is quantized, this holds for any value of the gauge coupling, provided the magnetic one-form symmetry emerges above the flavor symmetry. We give a practical criterion for the allowed unbroken subgroups and apply it to composite Higgs models. Cosets with a simple global group cannot support the 2-group once electroweak gauge anomalies cancel, whereas QCD-like cosets with gauged hyperbaryon number naturally do. There, the 2-group allows only vacua on which the class vanishes, such as the composite Higgs vacuum, and predicts stable $U(1)_C$-charged hyperbaryons and quantized anomalous couplings of the photon to the pNGBs and electroweak gauge bosons. We also consider the Remedios scenario, in which transverse vectors couple to the strong sector through their field strengths. A Remedios vector that is composite at the compositeness scale carries no non-trivial 2-group with an exact flavor symmetry of the UV theory. When it is hypercharge, as in the Remedios extension of the minimal composite Higgs model, this becomes a selection rule: the $SO(5)$-weighted sum of the $U(1)_X$ charges of the ultraviolet constituents must vanish.
\end{abstract}

\maketitle

\section{Introduction}
\label{sec:intro}

Composite Higgs models explain the lightness of the Higgs boson by making
it a pseudo-Nambu--Goldstone boson (pNGB) of a strongly coupled sector
\cite{Contino:2003ve,Agashe:2004rs,Giudice:2007fh,Contino:2010rs,Panico:2015jxa,Bellazzini:2014yua}. Strong dynamics at a scale $m_*$, with coupling
$1\lesssim g_*\lesssim4\pi$, breaks a global flavor symmetry $G$ to a
subgroup $H$, and the Higgs doublet lives in $G/H$ with decay constant
$f=m_*/g_*$. The electroweak group is a weakly gauged subgroup of $G$. In
fundamental realizations, the strong sector is a hypercolor gauge theory
with hyperfermions, and $G$ is their chiral flavor symmetry
\cite{Cacciapaglia:2014uja, Ferretti:2013kya}.

Such strong sectors typically carry, in addition, Abelian symmetries that
can be gauged: hyperbaryon number, non-anomalous combinations of
hyperfermion species numbers, or the $U(1)_X$ that enters hypercharge.
Gauging such a $U(1)$ adds a massless or light vector with its own
phenomenology. It can also provide the strong sector with new dynamical
ingredients. In the Remedios scenario of Ref.~\cite{Liu:2016idz}, for
instance, transverse vector bosons couple to the strong dynamics through
their field strengths with strength $g_*$, a pattern that requires the
vectors to take part in the strong dynamics themselves.

This paper asks a simple question: \emph{what does consistency require of
a strong sector that contains a massless Abelian gauge field?} For a global
symmetry, the answer would be 't~Hooft anomaly matching: the anomalies of
the UV fermions must be reproduced by the infrared (IR) degrees of
freedom. A gauged $U(1)$ with mixed anomalies with $G$ is different,
because these mixed anomalies are not 't~Hooft anomalies of any global
symmetry. The relevant structure is a \emph{generalized global symmetry}
\cite{Gaiotto:2014kfa}, namely a 2-group
\cite{Cordova:2018cvg,Benini:2018reh}. It plays the same role for a gauged
$U(1)$ that 't~Hooft anomaly matching plays for global symmetries: it
relates the UV fermion content to what must appear in the IR. See Refs.~\cite{Cordova:2022qtz,Davighi:2024zjp,Davighi:2024zip,Choi:2023pdp,Anber:2024gis,Brennan:2020ehu,Sehayek:2026pvu,Suzuki:2026xvf} for a non-comprehensive list of higher-group applications in particle physics phenomenology.

It is worth stating at the outset what the 2-group adds to familiar
reasoning. If the gauge coupling $e_C$ is weak, as it must be for an
elementary $U(1)_C$ to avoid a nearby Landau pole, many of the
constraints on the vacuum derived below can also be obtained by treating
$U(1)_C$ as a global symmetry and applying ordinary 't~Hooft anomaly
matching, and the infrared couplings that carry the anomaly are those of
the familiar Wess--Zumino--Witten term. The 2-group makes these
statements rigorous for the gauged theory and valid for any value of
$e_C$, including the case in which the photon takes part in the strong
dynamics and no weak-coupling limit is available. More importantly, it
implies constraints that have no counterpart in ordinary anomaly
matching: a 2-group of this type cannot be exact up to arbitrarily high
energies, and its one-form part must emerge above its zero-form part
\cite{Cordova:2018cvg}. This decides which kinds of vector can carry a
mixed anomaly with the flavor symmetry in the first place, and it is the
origin of our sharpest conclusions about composite vectors.

Let $U(1)_C$ denote an Abelian gauge field coupled to the strong sector,
with gauge coupling $e_C$, and let $G$ denote the continuous, approximate
flavor symmetry of the strong sector. We remain agnostic about the UV
completion of $U(1)_C$ and about how strongly its field strength couples
to the strong dynamics. We make only two assumptions:
\begin{itemize}
\item[\textbf{I.}] The mixed anomaly between $U(1)_C$ and $G$, encoded in
the 2-group class $\Theta$ of Sec.~\ref{sec:primer}, is known. Since
$\Theta$ is quantized, it can be computed in any description in which
both symmetries are realized, e.g.\ from a UV fermion content.
\item[\textbf{II.}] There are no magnetic monopoles of $U(1)_C$ below a
scale $\Lambda_C$, so that the magnetic one-form symmetry $U(1)_m^{[1]}$
exists below $\Lambda_C$.
\end{itemize}
We refer to these as Assumptions~I and~II. The scale
$\Lambda_C$ is set by magnetic monopoles or by the compositeness of the
vector itself. Throughout Secs.~\ref{sec:primer}--\ref{sec:CH},
$U(1)_C$ commutes with $G$; it is therefore distinct from hypercharge,
which is a gauged subgroup of $G$, and our main example is gauged
hyperbaryon number. In the Remedios scenario, the natural Abelian vector
is the hypercharge boson itself, which we treat in
Sec.~\ref{sec:remedios}.

Three scales therefore enter. The first is the compositeness scale $m_*$:
the strong dynamics at $m_*$ triggers the spontaneous breaking of $G$, so
that below $m_*$ the flavor symmetry is realized non-linearly. The second
is the flavor scale $E_G$, below which the flavor currents along which
$\Theta\neq0$ are approximately conserved, and the third is the one-form
scale $\Lambda_C$. Since $G$ must be a symmetry of the strong dynamics
above $m_*$ in order to be spontaneously broken by it, $m_*\lesssim E_G$.
If $\Theta\neq0$, the one-form symmetry must moreover emerge above the
flavor symmetry tied to it \cite{Cordova:2018cvg}, so that a non-trivial
class requires
\begin{equation}
m_*\;\lesssim\;E_G\;\lesssim\;\Lambda_C .
\label{eq:scales}
\end{equation}
The second inequality is the emergence-scale inequality of
Ref.~\cite{Cordova:2018cvg}, which is parametric rather than sharp. It is
a \emph{necessary} condition for a non-trivial class, not a sufficient
one: whether $\Theta\neq0$ is decided by the anomaly coefficients, and
Eq.~\eqref{eq:scales} decides only whether a non-zero value is
consistent. When it holds, the theory carries a 2-group in the window
$m_*\lesssim E\lesssim E_G$, and its anomaly must be matched by the
infrared theory below $m_*$, where $G$ is spontaneously broken. Our main results are:
\begin{enumerate}
\item \emph{The constraint.} If $\Theta$ is non-trivial, a
\emph{massless} $U(1)_C$ photon is possible only if either (a) $G$ is
spontaneously broken to a subgroup $H$ on which the class vanishes,
$\Theta|_H=0$, in which case the Goldstone bosons of $G/H$ carry the
anomaly; or (b) the infrared contains massless $U(1)_C$-charged fermions,
or more generally a gapless charged sector, that reproduce $\Theta|_H$. In
particular, a phase with a massless photon, an unbroken flavor subgroup
$H$ with $\Theta|_H\neq0$ (such as the chirally symmetric phase), and no
other gapless degrees of freedom is forbidden.
\item \emph{A simple test for the unbroken group.} Whether a vacuum is
allowed can be decided by computing triangle diagrams. For each generator
$T$ of the unbroken group $H$, compute the triangle with one $U(1)_C$
current and two $T$ currents. The vacuum is compatible with a massless
photon in the sense of (a) only if this coefficient vanishes for every
generator of $H$, and every linear combination of them. Three rules of thumb follow. Any gauged subgroup, such
as the electroweak group, passes the test automatically, because its
triangles are gauge anomalies and must cancel. All directions within a
single simple factor of $G$ contribute with the same sign, so they can
cancel only against directions of another factor with the opposite sign,
as the left- and right-handed factors do in the diagonal subgroup of
QCD-like cosets. Finally, counting the directions of each sign gives an
upper bound on the size of the unbroken group.
\item \emph{Composite Higgs models.} Consistent
embedding of the electroweak group forces the 2-group class to vanish for cosets
with a \emph{simple} global group, e.g.\ $SO(5)/SO(4)$, $SU(4)/Sp(4)$,
$SU(5)/SO(5)$. A non-trivial 2-group arises naturally for QCD-like cosets
$SU(N_f)_L\times SU(N_f)_R/SU(N_f)_V$, with $U(1)_C$ the gauged
hyperbaryon number. The 2-group then restricts the vacuum to patterns on
which the class vanishes, such as the composite Higgs vacuum, and the IR
theory contains a quantized coupling between the photon and
the pNGBs. This implies stable hyperbaryons whose $U(1)_C$ charge equals
the anomaly coefficient, and anomalous couplings of the $U(1)_C$ photon:
a pNGB--photon--electroweak-boson vertex, the analog of the
$\omega\pi^0\gamma$ coupling in QCD, and a photon--three-pNGB vertex, the
analog of $\omega\to3\pi$ \cite{Witten:1983tw,Kaymakcalan:1983qq}. The couplings are topological
and normalized by the charge coupling $e_C$, so their ratio to
$e_C$ measures, in principle, the integer anomaly coefficient. The first
leads to decays of the electroweak-triplet pNGBs into an electroweak
boson and the invisible $U(1)_C$ photon, and keeps the
$U(1)_C$ photon in thermal contact in the early universe, giving an additional contribution to the effective number of relativistic species
$\Delta N_{\rm eff}\simeq0.07$ if the reheating temperature exceeds its
decoupling temperature. With the standard electroweak
embedding and an odd number of hypercolors, the hyperbaryons carry
half-integer electric charge \cite{Ma:2015gra}. Gauging hyperbaryon
number makes them exactly stable and forces their relic to be
symmetric, which requires a reheating temperature
$T_{\rm RH}\lesssim m_{\mathcal B}/50$, where $m_{\mathcal B}$ is the mass of the stable hyperbaryon.
\item \emph{The Remedios vector.} The 2-group needs the vector to behave
like an elementary field, with its magnetic one-form symmetry emerging
above the flavor scale, while Remedios-strength multipoles need it to
behave like a composite one. A Remedios vector that is composite at
$m_*$, as in the technically natural realization of
Ref.~\cite{Liu:2016idz}, therefore carries no non-trivial 2-group with a
flavor symmetry of the UV theory. In the Remedios extension of the
minimal composite Higgs model, with global symmetry
$SO(5)\times\widetilde{SU}(2)\times U(1)_X$ and hypercharge as the
Remedios vector \cite{Liu:2016idz}, the class is controlled by a single
coefficient $\kappa^X$, the $SO(5)$-weighted sum of the $U(1)_X$ charges
of the strong-sector constituents. Compositeness of the hypercharge
boson therefore requires $\kappa^X=0$, a selection rule on any
ultraviolet completion of Remedios. It is satisfied when the
$SO(5)$-charged constituents are $X$-neutral or vectorlike under
$U(1)_X$.
\end{enumerate}
Because $\Theta$ is quantized, none of these statements depends on the
value of $e_C$ or on the dynamics that generates multipolar couplings of
the photon. They require only that a non-trivial class be consistent,
i.e.\ that the ordering~\eqref{eq:scales} hold. For a photon that is a
gauge field of the UV theory this is automatic: any consistent completion
of $U(1)_C$ at the scale $\Lambda_C$ where its monopoles appear must
cancel the mixed anomaly there, and the states that do so break the
flavor directions with $\Theta\neq0$ explicitly at or below $\Lambda_C$,
as in the example of Appendix~\ref{app:PS}. A photon that is entirely
composite, by contrast, must have $\Theta=0$ along every exact flavor
direction.

The paper is organized as follows. Section~\ref{sec:primer} introduces
one-form symmetries and 2-groups with a minimum of formalism.
Section~\ref{sec:constraint} states and explains the constraint, gives the
criterion for good subgroups, and discusses emergence scales.
Section~\ref{sec:CH} applies the constraint to fundamental composite Higgs
completions and discusses phenomenological consequences.
Section~\ref{sec:remedios} treats the Remedios scenario as a case study.
We conclude in Sec.~\ref{sec:conclusions}. Appendix~\ref{app:derivation}
derives the 2-group from the anomaly polynomial,
Appendix~\ref{app:GW} shows how the Goldstone bosons carry it, and
Appendix~\ref{app:PS} describes an ultraviolet completion of $U(1)_C$.

\section{Generalized symmetries}
\label{sec:primer}

\subsection{The photon as a Goldstone boson}

In any $U(1)$ gauge theory without magnetic monopoles, the Bianchi identity
$\partial_\mu\tilde F^{\mu\nu}=0$ is a conservation law. Magnetic flux
through any closed surface is conserved. This is a global symmetry of a new
kind, a \emph{one-form symmetry} $U(1)^{[1]}_m$ \cite{Gaiotto:2014kfa}. Its
charged objects are not particles but lines: the worldlines of external
monopoles ('t~Hooft lines). Two phases are possible:\footnote{A confining
phase, in which monopoles condense and Wilson loops obey an area law,
requires dynamical monopoles and is excluded below $\Lambda_C$ by Assumption~II.}
\begin{itemize}
\item \emph{Coulomb phase.} 't~Hooft loops obey a perimeter law,
$U(1)^{[1]}_m$ is spontaneously broken, and the massless photon is its
Goldstone boson \cite{Gaiotto:2014kfa}.
\item \emph{Higgs phase.} Magnetic flux is confined into strings,
't~Hooft loops obey an area law, $U(1)^{[1]}_m$ is unbroken, and the
photon is massive.
\end{itemize}
So ``the photon is massless'' is equivalent to the symmetry statement
``$U(1)^{[1]}_m$ is spontaneously broken''. This reformulation lets us
apply symmetry-breaking logic to the photon itself. Under Assumption~II,
$U(1)^{[1]}_m$ exists below the scale $\Lambda_C$. It cannot be exact at
all scales: a 2-group of the type discussed below must be emergent
\cite{Cordova:2018cvg}, as we discuss in Sec.~\ref{sec:robust}.

\subsection{Mixed anomalies}

Let $G$ denote the continuous flavor symmetry of the strong sector, which we take to be compact. Fermions that carry $U(1)_C$ charge and transform under $G$ can generate mixed $U(1)_C$--$G_i^2$ anomalies, where $G_i$ labels the simple non-Abelian factors of $G$. The corresponding triangle diagrams yield
\begin{equation}
\kappa_i
=\sum_{\text{Weyl }\psi}
q_C(\psi)\,\mathrm{ind}_i(\psi),
\label{eq:kappa}
\end{equation}
where the sum runs over left-handed Weyl fermions, $q_C(\psi)$ is their $U(1)_C$ charge, and $\mathrm{ind}_i(\psi)$ is the index of their representation under $G_i$, normalized to $1$ for the fundamental of $SU(N)$, and for other simple
groups so that the index of the smallest representation is one. The
index is a ratio,
$\mathrm{ind}(\mathbf r)=\tr_{\mathbf r}(T^aT^b)/\tr_{\rm F}(T^aT^b)$,
and does not depend on how the generators are normalized; in the
standard convention $\tr_{\rm F}(T^aT^b)=\tfrac12\delta^{ab}$, which we
use throughout, $\mathrm{ind}(\mathbf r)=2T(\mathbf r)$, with
$T(\mathbf r)$ the Dynkin index.

The mixed anomaly coefficients can be assembled into the degree-four characteristic class  \cite{Bilal:2008qx}
\begin{equation}
\Theta=\sum_i\kappa_i\,c_2(F_{G_i}),
\qquad
c_2(F)=\frac{1}{8\pi^2}\tr F\wedge F,
\label{eq:Theta}
\end{equation}
where $F_{G_i}$ denotes the background field strength for $G_i$. For readers less familiar with differential forms, $c_2(F)$ is simply the familiar instanton density: in components, $\int c_2(F)=\frac{1}{32\pi^2}\int d^4x\,\epsilon^{\mu\nu\rho\sigma}\tr F_{\mu\nu}F_{\rho\sigma}$, the same combination that appears in the axial anomaly. If $G$ contains Abelian factors $U(1)_a$, with field strengths $F_a$, $\Theta$ also contains terms built from $c_1(F_a)=F_a/2\pi$, the Abelian analog of $c_2$, namely $\frac12\sum_{a,b}\kappa_{ab}\,c_1(F_a)\wedge c_1(F_b)$ with $\kappa_{ab}=\sum_\psi q_C(\psi)\,q_a(\psi)\,q_b(\psi)$, where $q_a$ is the $U(1)_a$ charge. In components, $c_1(F_a)\wedge c_1(F_b)$ corresponds to $\frac{1}{16\pi^2}\epsilon^{\mu\nu\rho\sigma}F_{a\,\mu\nu}F_{b\,\rho\sigma}\,d^4x$, and terms with $a\neq b$ are included. More generally, $\Theta$ is defined by the 2-group structure itself, Eq.~\eqref{eq:Bshift} below, and can be read off in any description in which both $U(1)_C$ and $G$ are realized; when $U(1)_C$ acts on fermions, it is given by the triangle coefficients~\eqref{eq:kappa}. Throughout, we assume that the $U(1)_C^3$, $U(1)_C$--gravitational, and $U(1)_C$--hypercolor anomalies vanish, as required for consistent gauging of $U(1)_C$.

If $U(1)_C$ were global, the mixed anomaly encoded by $\Theta$ would be an ordinary 't~Hooft anomaly and would have to be matched in the infrared \cite{tHooft:1979rat}. Gauging $U(1)_C$ changes its interpretation. Gauge invariance requires a non-anomalous $U(1)_C$ Ward identity, which can be obtained by adding a local Bardeen counterterm that shifts the mixed anomaly entirely to the flavor-current Ward identities. In the presence of background flavor gauge fields $A^G_\mu$, these identities then contain the \emph{dynamical} field strength $f_C$ of $U(1)_C$. Schematically \cite{Cordova:2018cvg},
\begin{equation}
\partial_\mu J^\mu_G
\;\supset\;
\frac{\kappa}{8\pi^2}\,
\epsilon^{\mu\nu\rho\sigma}
f^C_{\mu\nu}\,\partial_\rho A^G_\sigma.
\label{eq:problem}
\end{equation}
The anomalous term is therefore operator-valued, rather than determined solely by background fields, and cannot be interpreted as an ordinary 't~Hooft anomaly of $G$ alone. If $G$ is treated as a conventional flavor symmetry, this Ward identity appears to imply that gauging $U(1)_C$ explicitly breaks it.

\subsection{The 2-group}

The resolution is that the magnetic one-form symmetry absorbs the term in
Eq.~\eqref{eq:problem}. We couple the magnetic current $f^C$ to a two-form
background $B_{\mu\nu}$ through 
\begin{equation}\label{eq:Bcoupling}
\frac{1}{2\pi}\int B\wedge f^C.
\end{equation}
 A $G$ rotation is then declared to be accompanied by a shift of $B$:
\begin{equation}
B\;\to\;B+d\Lambda-\frac{1}{4\pi}\sum_i\kappa_i\,\tr\bigl(\lambda_i\,dA_i^G\bigr)\,,
\label{eq:Bshift}
\end{equation}
where $\lambda_i$ are the (Lie-algebra-valued) parameters of background
gauge transformations of the flavor gauge fields $A_i^G$, the index $i$
labels the simple factors $G_i$ of $G$ (for instance $i=L,R$ in QCD-like
cosets), and $\Lambda$ is the one-form gauge parameter of the two-form
background $B$ that couples to the magnetic current $f^{C}$ of $U(1)^{[1]}_m$.
This shift cancels Eq.~\eqref{eq:problem} exactly (see
Appendix~\ref{app:derivation}). The flavor rotations and the magnetic
one-form transformations no longer form a direct product; they mix into a
2-group \cite{Cordova:2018cvg,Benini:2018reh},
\begin{equation}
\mathbb G=G^{(0)}\times_{\Theta}U(1)^{[1]}_m ,
\end{equation}
whose structure is labeled by the class $\Theta$ in Eq.~\eqref{eq:Theta}.

The phenomenological content can be summarized simply. \emph{A flavor
rotation is a genuine symmetry only when combined with a shift of the
magnetic-flux source.} It follows that a subgroup $K\subset G$ is a
symmetry on its own only if the shift~\eqref{eq:Bshift} vanishes on $K$,
i.e.\ only if $\Theta|_K=0$. We call such subgroups \emph{good subgroups}.

\subsection{Example: QCD with gauged baryon number}

QCD with $N_f$ massless flavors has
$G=SU(N_f)_L\times SU(N_f)_R$. With quark baryon charge $1/N_c$, the mixed
anomalies are $\kappa_L=+1$ and $\kappa_R=-1$, so
\begin{equation}
\Theta=c_2(F_L)-c_2(F_R).
\end{equation}
Gauging baryon number produces a 2-group
\cite{Cordova:2018cvg,Benini:2018reh}. A single chiral factor,
$SU(N_f)_L$ say, is not a good subgroup. The diagonal $SU(N_f)_V$ is a good
subgroup, because the two terms cancel. This is no accident: it follows
from the opposite signs of $\kappa_L$ and $\kappa_R$, which in turn follow
from the vectorlike nature of baryon number. We return to this example
several times below.

\section{The constraint}
\label{sec:constraint}

\subsection{Statement}

\noindent\textbf{Constraint.}
\emph{Under Assumption~II, suppose that the strong sector carries the 2-group
$G^{(0)}\times_\Theta U(1)^{[1]}_m$ in the window
$m_*\lesssim E\lesssim E_G$ of Eq.~\eqref{eq:scales}. If the IR contains a
massless $U(1)_C$ photon, then at least one of the following holds:}
\begin{itemize}
\item[(a)] \emph{$G$ is spontaneously broken to a good subgroup $H$,
$\Theta|_H=0$. The anomaly is carried by the Goldstone bosons of $G/H$.}
\item[(b)] \emph{The IR contains massless $U(1)_C$-charged fermions, or
more generally a gapless charged sector\footnote{This means that the IR vacuum may contain composite massless fermions, or that the theory flows to a CFT, e.g., a Banks-Zaks fixed point \cite{Banks:1981nn}.}, whose anomalies reproduce
$\Theta|_H$, where $H$ is the unbroken flavor group.}
\end{itemize}
\emph{Equivalently, a phase with a massless photon, an unbroken flavor
subgroup $H$ with $\Theta|_H\neq0$, and no other gapless degrees of
freedom is inconsistent.}

\subsection{Origin of the constraint}

\paragraph{Infrared argument.}
Below $m_*$, consider the general effective action $W[a,A^H,B]$ consistent with Assumption~II and the 2-group. It includes the Maxwell term, the background coupling
$
\frac{1}{2\pi}\int  B \wedge f^C,
$
the pNGB Lagrangian, and local interactions. Under a background $H$ transformation, the shift of $B$ in Eq.~\eqref{eq:Bshift} induces the variation
\begin{equation}
\delta_H W
\;\supset\;
-\frac{1}{8\pi^2}\sum_i\kappa_i
\int \tr\bigl(\lambda_i\,dA_i^G\bigr)\big|_H\wedge f^C.
\end{equation}
A consistent infrared realization must supply a compensating contribution. Within the assumed low-energy description, there are two possibilities:
\begin{enumerate}
\item The Goldstone sector reproduces the mixed anomaly through a Wess--Zumino--Witten-type term \cite{Wess:1971yu,Witten:1983tw}. Such a realization requires the anomaly to vanish upon restriction to the unbroken subgroup,
$\Theta|_H=0$. This yields option~(a). The explicit construction of this term, and the proof that its coefficient is fixed, are given in Appendix~\ref{app:GW}.
\item Massless $U(1)_C$-charged fermions, or more generally a gapless charged sector, reproduce the residual mixed anomaly, with coefficients matching $\Theta|_H$. This yields option~(b).
\end{enumerate}
A sector with no gapless degrees of freedom other than the photon cannot supply the required matching of a perturbative anomaly of a continuous symmetry \cite{tHooft:1979rat}. The constraint can thus be understood as anomaly matching for the 2-group symmetry \cite{Cordova:2018cvg,Benini:2018reh}.

\paragraph{Relation to 't~Hooft anomaly matching.}
When $U(1)_C$ is an elementary gauge field with a small coupling
$e_C(m_*)$, the constraint has a simple interpretation in terms of
ordinary anomaly matching. In the limit $e_C\to0$, $U(1)_C$ becomes a
global symmetry, and $\Theta$ becomes an ordinary mixed 't~Hooft anomaly
between $U(1)_C$ and $G$, carried in the ultraviolet by the
hyperfermions. The infrared must reproduce it, and, ignoring massless
charged fermions, there are two ways to do so.
\begin{itemize}
\item \emph{$U(1)_C$ is spontaneously broken.} Its Goldstone boson
$\phi$ then matches the anomaly through a coupling
$\phi\,\Theta$, analogous to the coupling of an axion to
$F\wedge F$. This works for any unbroken flavor group, including all of
$G$, so the flavor symmetry is unconstrained. Once $e_C$ is switched
on, $\phi$ is eaten, and the photon becomes massive: this is the Higgs
phase. Magnetic flux is then confined into strings, 't~Hooft loops obey
an area law, and the magnetic one-form symmetry $U(1)^{[1]}_m$ is
\emph{unbroken}.
\item \emph{$U(1)_C$ is unbroken.} The anomaly must then be carried by
the flavor sector: $G$ must be spontaneously broken to a subgroup $H$ on
which the anomaly vanishes, $\Theta|_H=0$, and the Goldstone bosons of
$G/H$ match it through the Wess--Zumino--Witten term. Once $e_C$ is
switched on, the photon remains massless: this is the Coulomb phase, in
which $U(1)^{[1]}_m$ is spontaneously \emph{broken} and the photon is its
Goldstone boson.
\end{itemize}
At weak coupling the 2-group constraint is therefore the statement that
the mixed anomaly must be matched by breaking \emph{either} $U(1)_C$
\emph{or} $G$. In the language of the 2-group, breaking $U(1)_C$ means
that $U(1)^{[1]}_m$ is unbroken, and then nothing constrains $G$, as in
the first row of Table~\ref{tab:phases}; an unbroken $U(1)_C$ means that
$U(1)^{[1]}_m$ is broken, and then the flavor group must be broken to a
good subgroup. The two symmetries that make up the 2-group cannot both
be unbroken (with a gapped charged spectrum), and this is the infrared
content of their mixing in Eq.~\eqref{eq:Bshift}.

This weak-coupling argument, however, relies on the limit $e_C\to0$
preserving the relevant phase of the strong sector, which is not
guaranteed when the photon participates in the strong dynamics through
its multipoles. When the photon is a composite state of the strong
sector, there is no UV global $U(1)_C$ to which ordinary matching could
be applied at all. The 2-group argument applies directly to the gauged
theory and requires no such limit: it follows from the symmetry
structure and its consistent realization in the infrared. Since $\Theta$
is quantized, it cannot change under continuous deformations of the
couplings, and its consequences hold for any value of $e_C$ and any
strength of the multipolar interactions, provided the ordering of
scales~\eqref{eq:scales} holds, so that the 2-group exists in the first
place. As discussed in Sec.~\ref{sec:robust}, this last condition is
non-trivial when the photon is itself composite.

\subsection{Phases at a glance}

Table~\ref{tab:phases} summarizes the allowed phases. The Higgs phase is
unconstrained by this argument. There, the anomaly can be carried by the
eaten Goldstone mode of $U(1)_C$. The
constraint has teeth precisely when the photon is massless, which is the
case of interest here.

\begin{table}[t]
\caption{Phases compatible with the 2-group
$G^{(0)}\times_\Theta U(1)^{[1]}_m$.}
\label{tab:phases}
\begin{ruledtabular}
\begin{tabular}{lll}
$U(1)_C$ photon & Flavor sector & Status\\
\hline
massive (Higgs) & any & allowed\\
massless & $G\to H$, $\Theta|_H=0$ & allowed\\
massless & $\Theta|_H\neq0$, & \textbf{forbidden}\\
 & gapless only via photon & \\
massless & $\Theta|_H\neq0$, massless & allowed with\\
 & charged fermions & free/CFT sector
\end{tabular}
\end{ruledtabular}
\end{table}

\subsection{The loophole: massless charged fermions}
\label{sec:loophole}

Option (b) is not empty. Consider QCD with $N_c=3$ and $N_f=2$ and gauged
baryon number. Suppose the vacuum preserves
$SU(2)_L\times SU(2)_R$ and contains massless color-singlet nucleons,
$N_L\in(\mathbf2,\mathbf1)_{+1}$ and
$\tilde N\in(\mathbf1,\bar{\mathbf2})_{-1}$ (the subscript is the baryon
charge, and $\tilde N$ is the conjugate of the right-handed nucleon).
Table~\ref{tab:nucleon} shows that this spectrum matches every anomaly,
including $\Theta$.

\begin{table}[t]
\caption{Anomaly matching for QCD with $N_c=3$, $N_f=2$: quarks vs.\
massless nucleons. $T$ is the index of the doublet.}
\label{tab:nucleon}
\begin{ruledtabular}
\begin{tabular}{lcc}
Anomaly & quarks (UV) & nucleons (IR)\\
\hline
$B\,SU(2)_L^2$ & $3\cdot\frac13\,T=T$ & $T$\\
$B\,SU(2)_R^2$ & $-T$ & $-T$\\
$B^3$, $B$--grav & $0$ & $0$\\
Witten $SU(2)_{L,R}$ & 3 doublets & 1 doublet
\end{tabular}
\end{ruledtabular}
\end{table}

In this phase the IR is infrared-free QED of Weyl nucleons, a free CFT. The
2-group is realized with $H=G$, and no pions are needed. Infrared
realizations of 2-group symmetry by free fields, such as the
Goldstone--Maxwell model and QED-like flows, are discussed in
Ref.~\cite{Cordova:2018cvg}. Real QCD breaks chiral symmetry, but that is
a dynamical fact, not a symmetry consequence. For $N_c=3$ and $N_f\geq3$,
't~Hooft's analysis \cite{tHooft:1979rat,Frishman:1980dq,Weinberg:1996kr}, under its
standard assumptions, rules out massless baryons, and option (a) is then
forced.

For model building, option (b) means \emph{light} fermions charged under
$U(1)_C$, whose masses are protected by the unbroken chiral symmetry and
arise only from explicit breaking of $G$. Whether such states are
acceptable is model dependent. In the QCD-like cosets of
Sec.~\ref{sec:CH} with $N_{\rm HC}=3$ they are excluded by 't~Hooft's
analysis, and for even $N_{\rm HC}$ all $U(1)_C$-charged states are
bosons; in Remedios, light charged states are allowed only with weak
monopole couplings (Sec.~\ref{sec:remedios}). Whenever no such states are
present, option (a) is forced. If option (b) is realized instead, it
predicts light charged states with distinctive phenomenology \cite{Ackerman:2008kmp}.

\subsection{Good subgroups: a practical criterion}
\label{sec:criterion}

For a connected group, the class $\Theta$ is equivalent, over the reals,
to an invariant symmetric bilinear form on the Lie algebra of $G$,
\begin{equation}
Q(T,T')=\sum_{\text{Weyl }\psi}q_C(\psi)\,\tr_\psi\bigl(TT'\bigr),
\label{eq:Q}
\end{equation}
whose diagonal entries $Q(T,T)$ are the triangle coefficients of one
$U(1)_C$ current and two currents of $G$ along the generator $T$. On a
simple factor $G_i$, $Q$ is $\kappa_i$ times a positive-definite invariant
form; on Abelian factors it is the matrix of $c_1\wedge c_1$ coefficients
in $\Theta$. A connected subgroup $K\subset G$ is good, $\Theta|_K=0$, if
and only if $Q$ vanishes identically on the Lie algebra of $K$.
Because $Q$ is symmetric, its diagonal values determine it completely,
$Q(T,T')=\tfrac12\bigl[Q(T+T',T+T')-Q(T,T)-Q(T',T')\bigr]$. A subgroup
$K$ is therefore good if and only if the triangle coefficient $Q(T,T)$
vanishes for every element $T$ of its Lie algebra, i.e.\ for every linear
combination of its generators, and not only for the generators of a
chosen basis. Within a simple factor, $Q$ is diagonal in any orthonormal
basis and checking the basis generators suffices. With several Abelian
factors, however, the off-diagonal entries $Q(T_a,T_b)$ need not vanish
and must be checked, as for $U(1)_R\times U(1)_X$ in
Sec.~\ref{sec:MCHM}. Three
consequences are useful in practice.
\begin{enumerate}
\item[(i)] \emph{Gauged subgroups are good.} If $K\subset G$ is gauged,
$Q|_K$ is the mixed gauge anomaly $U(1)_C$--$K^2$ of the strong sector,
which must be canceled. If the strong sector cancels its gauge anomalies
by itself, every gauged subgroup is automatically good, and the
constraint is a statement about the \emph{additional} flavor directions
that the vacuum leaves unbroken. If instead the cancellation involves
fermions outside the strong sector, $Q|_K\neq0$ is possible.
\item[(ii)] \emph{A simple factor carries a single sign.} If
$\kappa_i\neq0$, the triangle coefficient $\mathcal A(T)$ has the same
sign, that of $\kappa_i$, for every generator $T$ of the simple factor
$G_i$, because $\tr(T^2)>0$. No subgroup of $G_i$ alone can therefore be
good. Directions of $G_i$ can belong to a good subgroup only in
combination with directions of other factors whose coefficient has the
opposite sign, so that the contributions cancel. This is why the diagonal
subgroup of $SU(N)_L\times SU(N)_R$ is good, and it is the origin of the
no-go for simple $G$ in
Sec.~\ref{sec:simpleG}.
\item[(iii)] \emph{Counting bound.} Choose a basis of generators of $G$
in which the triangles do not mix different generators, and count the
generators whose triangle coefficient $\mathcal A(T)$ is positive, $p$,
and negative, $n$. Every positive direction contained in a good subgroup
must be canceled by a negative one, so a good subgroup can contain at
most $\min(p,n)$ such generators, plus any generators whose coefficient
vanishes. For example, for $SU(N)_L\times SU(N)_R$ with gauged
hyperbaryon number, $p=n=N^2-1$, and the bound is saturated by the
diagonal $SU(N)_V$. For the flavor group
$SO(5)\times\widetilde{SU}(2)\times U(1)_X$ of
Sec.~\ref{sec:nonsimple}, $p=10$ and $n=4$, so a good subgroup has at
most four generators.
\end{enumerate}
We use (iii) in Sec.~\ref{sec:nonsimple}.

\subsection{Emergence scales}
\label{sec:robust}

Further constraints follow from the analysis of RG flows with 2-group
symmetry in Ref.~\cite{Cordova:2018cvg}. Assuming CFT endpoints, an exact
2-group is incompatible with a conventional UV completion. A 2-group must
therefore be emergent, and the 1-form part must emerge at a higher scale
than the 0-form part tied to it,
$E_{\rm UV}(J^{(2)}_B)\gtrsim E_{\rm UV}(j^{(1)}_A)$, where $J^{(2)}_B$ and  $j^{(1)}_A$ are respectively the one-form and zero-form symmetry currents,   an inequality that
is parametric rather than sharp. The inequality was derived for an Abelian flavor symmetry, but it
applies equally to the non-Abelian flavor groups of interest here. The
reason is simple. If $\Theta\neq0$, there is at least one flavor generator
$T$ whose triangle coefficient $\mathcal A(T)$ [Eq.~\eqref{eq:AT} below]
is non-zero. Keeping only the background field along this one generator
reduces the problem to an Abelian flavor symmetry $U(1)_T$, whose 2-group
structure constant is $\mathcal A(T)$, and the inequality applies to it. Since $U(1)_T\subset G$, its current is approximately conserved wherever
those of $G$ are, so it emerges no lower than $G$ does, and the
inequality gives $E_G\lesssim E_{U(1)_T}\lesssim\Lambda_C$. Note also that the inequality
concerns the scale at which the magnetic one-form symmetry emerges, not
the strength of the photon's interactions. This has two consequences.

First, suppose the vector is entirely composite, emerging at the
compositeness scale, e.g.\ in a picture where the strong sector flows to an
emergent Coulomb phase. Its magnetic 1-form symmetry then emerges only
below $\Lambda_C\sim m_*$. If the flavor group $G$ is a symmetry of the UV theory
far above $m_*$, up to small spurions, as for the hyperfermions of a
composite Higgs model, the inequality requires the 2-group class along
these directions to vanish. Such a photon carries no 2-group with $G$, and
the anomalous coupling~\eqref{eq:aJ} is absent. A direct argument from
the Ward identities of $G$, which does not rely on the inequality, is
given in Sec.~\ref{sec:remedios2group}. If instead $G$ itself emerges only at $m_*$, the
inequality does not exclude a non-trivial 2-group. By contrast, a
photon that is a gauge field of the UV theory, with a weak charge coupling
and no monopoles below some high scale, has its magnetic symmetry emerging
far above $m_*$; the inequality is then satisfied, and all the constraints
of this paper apply, independently of how its $g_*$ multipoles arise.

Second, an elementary $U(1)_C$ is infrared free, and its Landau pole
must be resolved by new physics. Intermediate stages need not end the
magnetic symmetry: embedding $U(1)_C$ in $SU(2)\times U(1)'$, as
electromagnetism sits in $SU(2)_W\times U(1)_Y$, produces no isolated
monopoles and postpones the Landau pole to that of $U(1)'$, which then
carries the magnetic one-form symmetry. The symmetry $U(1)^{[1]}_m$ ends
only where the last Abelian factor is embedded in a semisimple group,
which produces magnetic monopoles, or where the field-theory description
breaks down. We denote this scale by $\Lambda_C$; the magnetic symmetry
emerges only below it. In the QCD-like cosets of Sec.~\ref{sec:CH}, the axial directions of
$SU(N_f)_L\times SU(N_f)_R$, along which $\Theta\neq0$, must then emerge at
or below $\Lambda_C$: the UV completion of $U(1)_C$ must break them
explicitly. In composite Higgs models this is natural, since $G$ is already
broken explicitly by the flavor physics at a scale $\Lambda_{\rm UV}$, and
the condition becomes $\Lambda_C\gtrsim\Lambda_{\rm UV}$. It disfavors a
strong \emph{charge} coupling, whose Landau pole would lie only a few times
above $m_*$; as discussed in Sec.~\ref{sec:remedios}, Remedios does not
require one. An illustrative completion, in which
$SU(N_{\rm HC})\times U(1)_C$ is embedded in $SU(N_{\rm HC}+1)$ in the
manner of Pati--Salam, is described in Appendix~\ref{app:PS}. It realizes
the ordering~\eqref{eq:scales} explicitly, predicts a perturbative charge
coupling, $e_C\ll1$, and requires a tuning of the hyperfermion
masses.

\section{Implications for composite Higgs completions}
\label{sec:CH}

We now take the strong sector to be a composite Higgs theory
\cite{Giudice:2007fh,Contino:2010rs,Panico:2015jxa,Ferretti:2013kya}: a hypercolor group $G_{\rm HC}$ with
hyperfermions, whose condensate breaks the global symmetry $G$ to $H$. As is
standard, we embed the electroweak group $G_{\rm SM}\subset G$ so that it
lies inside the unbroken subgroup $H_0$ of a reference vacuum $\Sigma_0$,
in which electroweak symmetry is unbroken and the hyperfermions are
vectorlike under $G_{\rm SM}$. The physical vacuum
$\Sigma_\theta=\Omega_\theta\Sigma_0\Omega_\theta^\dagger$ is misaligned by
an angle $\theta$, which is generated radiatively by the top-quark and gauge
couplings. Its unbroken group is $H_\theta=\Omega_\theta H_0\Omega_\theta^\dagger$,
which no longer contains $G_{\rm SM}$, so electroweak symmetry is broken
with $v=f\sin\theta$. Two facts make the choice of vacuum irrelevant for
what follows. First, the gauge-anomaly condition below depends only on
the embedding $G_{\rm SM}\subset G$. Second, since $\Theta$ is
conjugation invariant, $\Theta|_{H_\theta}=0$ if and only if
$\Theta|_{H_0}=0$.

\emph{Weak gauging and explicit breaking.} Gauging the electroweak group
plays two distinct roles. First, it must be consistent with the 2-group:
gauging a subgroup $K\subset G$ is allowed only if the mixed
$U(1)_C$--$K^2$ anomaly vanishes, which is precisely the condition
$\Theta|_K=0$ [Eq.~\eqref{eq:gaugeanom} below]. Second, it breaks $G$
explicitly. Once $G_{\rm SM}$ is gauged, only the generators of $G$ that
commute with $G_{\rm SM}$ remain exact global symmetries, and the exact
2-group of the gauged theory involves only this commutant. The full
2-group $G^{(0)}\times_\Theta U(1)^{[1]}_m$ is then a 2-group of an
approximate symmetry, and its constraint holds in the limit of vanishing
$G$-breaking spurions, which include the electroweak gauge couplings,
the couplings that generate the SM Yukawas, and hyperfermion masses, but
\emph{not} the coupling $e_C$ of the $G$-singlet $U(1)_C$. This is the
same limit in which the vacuum of a composite Higgs model is determined at
leading order. The spurions then generate the pNGB potential, which gives
the pNGBs their masses and misaligns the vacuum within the allowed
family; since $\Theta$ is conjugation invariant, a misaligned vacuum
$H_\theta$ is good if and only if the reference vacuum $H_0$ is. Option
(a) requires $G$ to be broken spontaneously to a good subgroup; it does
not require the Goldstone bosons to be exactly massless. In particular,
the topological coupling of Eq.~\eqref{eq:aJ} below is fixed by the quantized
coefficient $\kappa$ and is unaffected by the pNGB masses at leading
order, just as the $\omega\to3\pi$ vertex survives non-zero quark masses
in QCD.

\emph{Conditions for the composite Higgs analysis.} The general
framework rests only on Assumptions~I and~II of the Introduction. Its
application to composite Higgs models in this section and the next
involves three further working conditions, which concern the composite
Higgs setup rather than the 2-group itself. \emph{Self-contained anomaly
cancellation}: the strong sector cancels its own gauge anomalies. This holds when the SM fermions
are elementary and $U(1)_C$-neutral, since they cancel their gauge
anomalies among themselves, and it is what makes gauged subgroups
automatically good [rule (i) of Sec.~\ref{sec:criterion}]. If the
cancellation involved states outside the strong sector, gauged subgroups
could carry a non-zero class; Step~3 below shows that such states must
then be light. \emph{Spurion limit}: the constraints are exact in the
limit of vanishing $G$-breaking spurions and hold up to corrections of
the same order as the pNGB potential once these are switched on.
\emph{Allowed versus realized vacua}: the 2-group restricts which vacua
are \emph{allowed}; it does not determine
which allowed vacuum the strong dynamics realizes. Statements below that
a vacuum is selected or forbidden should be read in this sense.

\subsection{Why simple global groups do not support a 2-group}
\label{sec:simpleG}

In this subsection we ask which composite Higgs cosets can host a
non-trivial 2-group at all. The answer turns out to be very restrictive:
if the global symmetry $G$ is a \emph{simple} group, as in most popular
cosets, then the mixed anomaly $\Theta$ between $U(1)_C$ and $G$ must
vanish, and no 2-group arises. Three independent reasons lead to this
conclusion. We explain each in turn, first in general and then for the
concrete example $SU(4)/Sp(4)$.

\paragraph{Step 1: which anomalies must vanish.}
Both the electroweak group $G_{\rm SM}=SU(2)_W\times U(1)_Y$ and $U(1)_C$
are gauged. Any triangle anomaly involving \emph{only} gauged currents is a
gauge anomaly and must cancel, otherwise the theory is inconsistent. Three
such anomalies involve $U(1)_C$:
\begin{equation}
SU(2)_W^2\text{--}U(1)_C,\qquad
U(1)_Y^2\text{--}U(1)_C,\qquad
U(1)_C^2\text{--}U(1)_Y .
\end{equation}
The first two are mixed anomalies between $U(1)_C$ and a subgroup of $G$.
They are therefore obtained by restricting the class $\Theta$ of
Eq.~\eqref{eq:Theta} to the electroweak directions, and their cancellation
reads
\begin{equation}
\Theta\big|_{G_{\rm SM}}=0 .
\label{eq:gaugeanom}
\end{equation}
The third, $\sum_\psi q_C^2(\psi)\,Y(\psi)=0$, is not contained in
$\Theta$ (it is quadratic in $U(1)_C$) and must be checked separately. Notice that we assume the SM fermions are neutral under $U(1)_C$. 

Here and below, ``restricting $\Theta$ to a subgroup $K\subset G$'' simply
means: switch on background gauge fields only in the directions of $K$,
and ask whether the $U(1)_C$--$G^2$ triangle still gives a non-zero
result. For a single generator $T$ of $G$, the triangle with two
insertions of $T$ and one of $U(1)_C$ is proportional to
\begin{equation}
\mathcal A(T)=\sum_{\text{Weyl }\psi}q_C(\psi)\,\tr_\psi\bigl(T^2\bigr),
\label{eq:AT}
\end{equation}
which is $Q(T,T)$ of Eq.~\eqref{eq:Q}, and $\Theta|_K=0$ means $\mathcal A(T)=0$ for every element $T$ of the Lie algebra of $K$.

\paragraph{Step 2: for simple $G$, the anomaly cannot vanish on
$SU(2)_W$.}
If $G$ is simple, then by Schur's lemma a $U(1)_C$ that commutes with $G$
acts with a single charge on each irreducible $G$-multiplet, and on each
multiplet $\tr_{\mathbf r}(T^2)=\mathrm{ind}(\mathbf r)\,\tr_{\rm F}(T^2)$.
Summing over \emph{all} hyperfermions, however many multiplets they form,
Eq.~\eqref{eq:AT} becomes
\begin{equation}
\mathcal A(T)=\kappa\;\tr_{\rm F}\bigl(T^2\bigr),\qquad
\kappa=\sum_{\text{Weyl }\psi}q_C(\psi)\,\mathrm{ind}(\psi),
\end{equation}
so that $\Theta=\kappa\,c_2(F_G)$ is fixed by a single coefficient. The
crucial point is that $\tr_{\rm F}(T^2)$ is \emph{strictly positive}
for every non-zero Hermitian generator $T$, because it is a sum of
squares of its eigenvalues. Hence $\mathcal A(T)$ has the same sign as
$\kappa$ for \emph{every} direction $T$ in $G$. No cancellation between
different directions is possible, and choosing $T\in SU(2)_W$ gives
$\mathcal A(T)\neq0$ whenever $\kappa\neq0$. Equation~\eqref{eq:gaugeanom}
therefore forces $\kappa=0$, and with it $\Theta=0$ on all of $G$. This
holds for any number of multiplets. The multiplet structure decides only
whether a $U(1)$ commuting with $G$ can be gauged at all: for a single
multiplet with charge $q$ in the hypercolor representation $R$,
$\kappa=q\dim R\,\mathrm{ind}(\mathbf r)\neq0$, so such a $U(1)$ cannot be
gauged; with several multiplets, $\kappa=0$ can be arranged, but the
class is then trivial.

\emph{Example: $SU(4)/Sp(4)$ with a single multiplet.} Take four Weyl hyperfermions $\psi_{1,\dots,4}$
in a pseudoreal representation $R$ of hypercolor\footnote{For $N_f$ flavors of Weyl hyperfermions in a real representation of
hypercolor (e.g.\ the adjoint of $SU(N_{\rm HC})$, the $\mathbf 6$ of
$SU(4)_{\rm HC}$, or the vector of $SO(N_{\rm HC})$), the flavor symmetry
is $SU(N_f)$ and the condensate, which is symmetric in flavor, breaks it to
$SO(N_f)$. For a pseudoreal representation (e.g.\ the fundamental of
$Sp(2N_{\rm HC})$, including $SU(2)_{\rm HC}$), the condensate is
antisymmetric in flavor and breaks $SU(N_f)$ to $Sp(N_f)$. For a complex
representation, $N_f$ Weyl fermions in $R$ and $N_f$ in $\bar R$ give
$SU(N_f)_L\times SU(N_f)_R\to SU(N_f)_V$ \cite{Peskin:1980gc,Preskill:1980mz}.}, forming the $\mathbf 4$
of $G=SU(4)$, with the electroweak group embedded through
$SU(2)_L\times SU(2)_R\subset Sp(4)\subset SU(4)$, under which
$\mathbf 4=(\mathbf 2,\mathbf 1)\oplus(\mathbf 1,\mathbf 2)$. A $U(1)_C$
commuting with $SU(4)$ assigns the same charge $q$ to all four
$\psi_i$. The $SU(2)_W^2$--$U(1)_C$ anomaly then receives a contribution
$q$ from each hypercolor component of the doublet $\psi_{1,2}$, and
nothing can cancel it within the strong sector:
\begin{equation}
\mathcal A_{SU(2)_W^2U(1)_C}=q\,\dim R\;\tr_{\mathbf 2}\bigl(T_W^2\bigr)
\neq0 .
\end{equation}
In terms of characteristic classes,
$c_2(F_G)\to c_2(F_L)+c_2(F_R)$ with \emph{equal} signs.

\emph{Contrast with product groups.} For $G=SU(N_f)_L\times SU(N_f)_R$
with $\kappa_L=-\kappa_R$ (Sec.~\ref{sec:CH}), a generator of the diagonal
subgroup is $T=(t,t)$, and Eq.~\eqref{eq:AT} gives
$\kappa\,\tr t^2-\kappa\,\tr t^2=0$. The two chiral factors contribute
with opposite signs and cancel. This cancellation is exactly what a simple
group cannot provide.

The same conclusion applies to every coset with simple $G$, including
$SO(5)/SO(4)$, $SU(4)/Sp(4)\simeq SO(6)/SO(5)$, $SU(5)/SO(5)$ and
$SU(6)/Sp(6)$: a massless $U(1)_C$ photon whose anomalies involve the same $G$ that
contains $G_{\rm SM}$ has $\kappa=0$, and therefore no 2-group.

\paragraph{Step 3: the only loophole leads back to light charged
fermions.}
The argument above assumes that the $SU(2)_W^2$--$U(1)_C$ anomaly must
cancel \emph{within} the strong sector. Strictly, only the total anomaly
must vanish. One could add fermions outside the strong sector, charged
under both $SU(2)_W$ and $U(1)_C$, whose contribution cancels
$q\,\dim R\,\tr(T_W^2)$. But a set of fermions that carries a net
$SU(2)_W^2$--$U(1)_C$ anomaly is necessarily \emph{chiral} under
$SU(2)_W\times U(1)_C$: no mass term can pair them while preserving both
symmetries. Their masses can then arise only from electroweak symmetry
breaking, just as for the SM fermions, so $m\lesssim4\pi v$. Such states
are light and $U(1)_C$-charged. This
loophole is therefore a version of option~(b) of Sec.~\ref{sec:constraint}.

\paragraph{Step 4: in hypercolor models, the condensate Higgses
$U(1)_C$.}
There is a second, independent obstruction in hypercolor realizations of
simple-$G$ cosets, and it does not involve anomalies at all. Cosets such as
$SU(4)/Sp(4)$ and $SU(5)/SO(5)$ arise from hyperfermions in a pseudoreal or
real representation $R$ of the hypercolor group. In that case the hypercolor-singlet condensate
that breaks $G\to H$ is a \emph{diquark}, $\langle\psi\psi\rangle$, rather
than a pairing $\langle\tilde\psi\psi\rangle$ of $\psi$ with a fermion
$\tilde\psi$ in the conjugate representation. A $U(1)$
that commutes with $G$ acts on all $\psi$ with a common charge $q$, so the
condensate carries charge $2q$. If this $U(1)$ is gauged, the condensate
Higgses it, exactly as a charged Higgs vacuum expectation value would, and
the photon becomes massive.

In contrast,
for complex representations the condensate $\langle\tilde\psi\psi\rangle$
is neutral under hyperbaryon number, which is why gauged hyperbaryon
number can remain massless (Sec.~\ref{sec:CH}). Consequently, in real or pseudoreal models, a $U(1)_C$ that commutes
with $G$ and acts on the hyperfermions that form the composite Higgs is
necessarily Higgsed by their condensate. A massless $U(1)_C$ photon can
therefore couple only to fields outside this sector.

\paragraph{Step 5: a simple flavor group in a separate sector.}
Finally, suppose $U(1)_C$ has its mixed anomalies with a simple flavor
group $G'$ of a separate (e.g.\ dark) sector that does not contain
$G_{\rm SM}$. Then gauge-anomaly cancellation no longer forces
$\kappa=0$, and a non-trivial 2-group exists. The positivity argument of
Step~2 still applies, however: $\mathcal A(T)\neq0$ for every non-zero
generator $T$ of $G'$. Hence $\Theta|_{H'}\neq0$ for any unbroken subgroup
$H'\subset G'$ that contains even a single $U(1)$. Option~(a) of
Sec.~\ref{sec:constraint} would require $G'$ to be broken completely,
leaving at most a finite unbroken subgroup. If instead $G'$ retains any
continuous unbroken subgroup, a massless $U(1)_C$ requires massless
$U(1)_C$-charged fermions.

\paragraph{Example: a partially non-simple flavor group.}
\label{sec:nonsimple}
The Remedios extension of the minimal composite Higgs model
(Sec.~\ref{sec:MCHM}) has the flavor group
$G=SO(5)\times\widetilde{SU}(2)\times U(1)_X$, with the weak $SU(2)_W$ the
diagonal subgroup of $SU(2)_L\subset SO(4)\cong SU(2)_L\times SU(2)_R\subset SO(5)$ and
$\widetilde{SU}(2)$, and $Y=T_{3R}+X$. It lies between the simple cosets
above and the QCD-like cosets we discuss below, and shows how far an additional
factor relaxes the no-go. Consider an elementary $U(1)_C$ that commutes
with all of $G$. The $SU(2)_L$ and $SU(2)_R$ factors of
$SO(4)\cong SU(2)_L\times SU(2)_R$ have embedding index one in $SO(5)$,
as one checks from $\mathbf4\to(\mathbf2,\mathbf1)\oplus(\mathbf1,\mathbf2)$
and $\mathbf5\to(\mathbf2,\mathbf2)\oplus(\mathbf1,\mathbf1)$, so
\begin{equation}
c_2\bigl(SO(5)\bigr)\big|_{SO(4)}=c_2(L)+c_2(R).
\label{eq:SO5restriction}
\end{equation}
Define $\kappa_{SO(5)}$, $\kappa_{\widetilde{SU}(2)}$ and
$\kappa_{XX}\equiv\sum q_CX^2$ as in Eq.~\eqref{eq:kappa}. Assuming that the SM fermions are neutral under $U(1)_C$ and requiring the
strong sector to cancel the gauge anomalies on its own gives
\begin{align}
U(1)_C\,SU(2)_W^2:&\quad \kappa_{SO(5)}+\kappa_{\widetilde{SU}(2)}=0,\nonumber\\
U(1)_C\,U(1)_Y^2:&\quad \kappa_{SO(5)}+\kappa_{XX}=0,\label{eq:MCHMgauge}\\
U(1)_C^2\,U(1)_Y:&\quad \textstyle\sum q_C^2X=0 ,\nonumber
\end{align}
where in the second line the cross term $\sum q_CT_{3R}X$ vanishes because
$T_{3R}$ is traceless on each $SO(4)$ multiplet. Unlike the simple case,
$\kappa\equiv\kappa_{SO(5)}\neq0$ is now allowed, since $SU(2)_W$
receives opposite contributions from $SO(5)$ and $\widetilde{SU}(2)$.
The class is
\begin{equation}
\Theta=\kappa\Big[c_2\bigl(SO(5)\bigr)-c_2\bigl(\widetilde{SU}(2)\bigr)
-\tfrac12\,c_1(X)^2\Big],
\end{equation}
where $c_1(X)=F_X/2\pi$ and the coefficient of $c_1(X)^2$ is half the
triangle coefficient $\kappa_{XX}=-\kappa$, as follows from
$\sum q_C\,\tr(F^2)=8\pi^2[\kappa_{SO(5)}c_2(SO(5))+\kappa_{\widetilde{SU}(2)}
c_2(\widetilde{SU}(2))+\tfrac12\kappa_{XX}c_1(X)^2]$, with ten positive directions, from $SO(5)$, and only four negative ones,
from $\widetilde{SU}(2)$ and $U(1)_X$. In the composite Higgs vacuum,
$H=SO(4)\times\widetilde{SU}(2)\times U(1)_X$,
Eq.~\eqref{eq:SO5restriction} gives
$\Theta|_H=\kappa\,[c_2(L)+c_2(R)-c_2(\widetilde{SU}(2))-\tfrac12c_1(X)^2]$,
which vanishes only for $\kappa=0$. However, we know that $\kappa=\kappa_{SO(5)}\neq0$, and hence,  by rule (iii) of
Sec.~\ref{sec:criterion}, a good subgroup has at most four generators,
and if it keeps the electroweak group unbroken, it must contain
$SU(2)_D\times U(1)_Y$, which is good by rule (i). The largest good
vacuum is therefore
\begin{equation}
SO(5)\times\widetilde{SU}(2)\times U(1)_X\;\longrightarrow\;
SU(2)_D\times U(1)_Y\,,
\label{eq:goodMCHM}
\end{equation}
and $\Theta|_{SU(2)_D\times U(1)_Y}=0$.
Each good generator pairs a positive direction with a negative one: the
three generators of $\widetilde{SU}(2)$ pair with $SU(2)_L$ to form
$SU(2)_D$, and $X$ pairs with $T_{3R}$ to form $Y$. The generators
$T^{1,2}_R$ have no partner. The vacuum~\eqref{eq:goodMCHM} has ten pNGBs, all $U(1)_C$-neutral.
Under $SU(2)_W\times U(1)_Y$, with $SU(2)_W\equiv SU(2)_D$, they are the
Higgs doublet $(\mathbf2)_{1/2}$, a real triplet $(\mathbf3)_0$ from
$SU(2)_L\times\widetilde{SU}(2)/SU(2)_D$, and a complex charged singlet
$(\mathbf1)_{1}$ and a real neutral singlet $(\mathbf1)_0$ from
$SU(2)_R\times U(1)_X/U(1)_Y$. Custodial $SU(2)_R$ is broken
spontaneously at the scale $f$, so the $T$ parameter\footnote{$\hat T$ is the oblique electroweak parameter. It equals $\rho-1$, with
$\rho=m_W^2/(m_Z^2\cos^2\theta_W)$. A custodially symmetric
sector contributes $\hat T=0$; electroweak precision data require
$|\hat T|\lesssim10^{-3}$.} is no longer
protected~\cite{Peskin:1991sw,Barbieri:2004qk}. Once the vacuum is misaligned by $\theta$, the strong sector
contributes $\hat T=c_T\,\sin^2\theta=c_T\,v^2/f^2$ with $c_T=\mathcal O(1)$,
as in composite Higgs models without custodial symmetry. The bound $|\hat T|\lesssim10^{-3}$ then requires
$v^2/f^2\lesssim10^{-3}/c_T$, i.e.\ $f\gtrsim3.5$--$8$~TeV for
$c_T\sim0.2$--$1$, a tuning which is far more severe than in the minimal
model. Whether the strong dynamics selects this vacuum is a separate
question, which the 2-group does not address. A non-zero class is thus compatible with an
unbroken custodial symmetry only through option (b) of
Sec.~\ref{sec:constraint}. 

\paragraph{Summary.}
For a simple global group, the $U(1)_C$--$G^2$ anomaly has the same sign
in every direction of $G$, so it cannot vanish on any continuous subgroup.
If $G$ contains the electroweak group, gauge invariance therefore forces
the anomaly, and with it the 2-group, to vanish, unless light chiral
$U(1)_C$-charged fermions are added. In addition, in real and pseudoreal
hypercolor models the diquark condensate Higgses any such $U(1)_C$. A
non-trivial 2-group with a massless $U(1)_C$ photon thus requires a
\emph{product} group with anomalies of opposite sign, which is precisely
the QCD-like structure studied next.

\subsection{QCD-like cosets and gauged hyperbaryon number}

Now take hyperfermions in a complex representation $R$ of $G_{\rm HC}$, the hypercolor group
\cite{Peskin:1980gc,Preskill:1980mz}:
$N_f$ Weyl fermions $\psi$ in $R$ and $N_f$ in $\bar R$. The global group is
$G=SU(N_f)_L\times SU(N_f)_R\times U(1)_{\mathcal B}$, and the condensate
breaks $G\to SU(N_f)_V\times U(1)_{\mathcal B}$, up to misalignment. Identify
$U(1)_C\equiv U(1)_{\mathcal B}$, with hyperfermion charge $q$. Then:
\begin{itemize}
\item All anomalies that would obstruct gauging vanish automatically,
because the charge assignment is vectorlike.
\item $\kappa_L=-\kappa_R=q\,\dim R\equiv\kappa$ (each flavor contributes
$q$ once per hypercolor component), so
$\Theta=\kappa[c_2(F_L)-c_2(F_R)]$.
\item With $G_{\rm SM}$ in $SU(N_f)_V$, Eq.~\eqref{eq:gaugeanom} holds
automatically.
\end{itemize}
The 2-group is therefore non-trivial, and the constraint of
Sec.~\ref{sec:constraint} now does work beyond gauge-anomaly cancellation.
It requires $\Theta$ to vanish on the \emph{whole} unbroken group, not just
on $G_{\rm SM}$. The condensate pattern $SU(N_f)_L\times
SU(N_f)_R\to SU(N_f)_V$, and its misaligned conjugates
$\{(g,\Omega g\Omega^\dagger)\}$, satisfy this. Patterns that leave a chiral
subgroup with $\Theta\neq0$ unbroken are forbidden unless $U(1)_C$ is
Higgsed or massless composite hyperbaryons are present.

It is instructive to test this on a pattern that is \emph{not} excluded by
the cubic anomalies,
$SU(N_f)_L\times SU(N_f)_R\to SO(N_f)_L\times SO(N_f)_R$. For a complex
representation $R$, the diquark $\psi\psi$ is not a hypercolor singlet,
since $R\otimes R\not\ni\mathbf 1$, so it cannot serve as an order
parameter in the confining vacuum. Gauge-invariant order parameters for
this pattern nevertheless exist. An example is the four-fermion operator
\begin{equation}
\mathcal O_{ij}{}^{i'j'}\sim(\psi_i\psi_j)(\tilde\psi^{i'}\tilde\psi^{j'}),
\end{equation}
with each diquark in the symmetric part of $R\otimes R$ (respectively
$\bar R\otimes\bar R$), so that it is flavor symmetric. $\mathcal O$ is a
hypercolor singlet, transforms as $(\mathrm{Sym},\overline{\mathrm{Sym}})$
of $SU(N_f)_L\times SU(N_f)_R$, and is \emph{neutral} under
$U(1)_{\mathcal B}$. A condensate
$\langle\mathcal O_{ij}{}^{i'j'}\rangle\propto\delta_{ij}\delta^{i'j'}$ preserves
$SO(N_f)_L\times SO(N_f)_R$ and does not Higgs $U(1)_C$.

Ordinary cubic anomaly matching does not exclude this vacuum. The
$SU(N_f)^3_{L,R}$ anomalies restrict to zero on $SO(N_f)$, because the
fundamental of $SU(N_f)$ restricts to the real vector of $SO(N_f)$, and
their broken part is carried by the $SU(N_f)/SO(N_f)$
Wess--Zumino--Witten term. What excludes it is the mixed anomaly
$U(1)_{\mathcal B}$--$SU(N_f)^2$, whose restriction to $SO(N_f)$ is
non-zero. When $U(1)_{\mathcal B}$ is a global symmetry, this is standard
't~Hooft matching. Once $U(1)_{\mathcal B}$ is gauged it is no longer a
global symmetry, and ordinary matching does not apply, particularly if
the photon participates in the strong dynamics. The 2-group carries the
constraint over to the gauged theory: since
$\Theta|_{SO(N_f)_L\times SO(N_f)_R}\neq0$, a vacuum with this unbroken
symmetry, a massless $U(1)_C$ photon and a gapped spectrum is forbidden for
any value of $e_C$.

\paragraph{Example: the $SU(4)\times SU(4)/SU(4)$ model.}
We now illustrate the general discussion with a concrete composite Higgs
model, the composite two-Higgs-doublet model of Ref.~\cite{Ma:2015gra}. We
go through it step by step: the field content, the embedding of the
electroweak group, the $U(1)_C$ charges and their anomalies, the vacuum and
its pNGBs, and finally what the 2-group implies.

\emph{(i) Field content and global symmetry.}
The hypercolor group is $SU(N_{\rm HC})$, with $N_f=4$ Dirac hyperfermions
in the fundamental representation. In terms of left-handed Weyl fields, we
have
\begin{equation}
\psi_i\in(\mathbf N_{\rm HC},\mathbf 4,\mathbf 1),\qquad
\tilde\psi^i\in(\bar{\mathbf N}_{\rm HC},\mathbf 1,\bar{\mathbf 4}),
\qquad i=1,\dots,4,
\end{equation}
under $SU(N_{\rm HC})\times SU(4)_L\times SU(4)_R$. The $\psi_i$ are the
left-handed components of the Dirac fermions and the $\tilde\psi^i$ are the
conjugates of the right-handed ones. Because the representation is complex,
the left- and right-handed components can be rotated independently, and
the global symmetry is
$G=SU(4)_L\times SU(4)_R\times U(1)_{\mathcal B}$, exactly as in QCD with
four flavors. Hyperbaryon number $U(1)_{\mathcal B}$ assigns charge $+q$ to
$\psi$ and $-q$ to $\tilde\psi$, i.e.\ the same charge $q$ to both
chiralities of each Dirac fermion.

\emph{(ii) Embedding of the electroweak group.}
The electroweak group must sit inside the diagonal $SU(4)_V$, which is
unbroken in the reference vacuum. Concretely, one uses the block-diagonal
subgroup $SU(2)_L\times SU(2)_R\subset SU(4)_V$, under which the
fundamental splits as
$\mathbf 4=(\mathbf 2,\mathbf 1)\oplus(\mathbf 1,\mathbf 2)$, and
identifies $SU(2)_W\equiv SU(2)_L$ and $Y=T^3_R$. The first two flavors,
$\psi_{1,2}$, then form an $SU(2)_W$ doublet with $Y=0$. The last two,
$\psi_{3,4}$, are $SU(2)_W$ singlets with $Y=\pm\tfrac12$
(Table~1 of Ref.~\cite{Ma:2015gra}). The $\tilde\psi^i$ carry the conjugate charges, so each
Dirac fermion has the same electroweak quantum numbers for both
chiralities. The theory is therefore vectorlike under $G_{\rm SM}$, and the
hyperfermions contribute no electroweak gauge anomalies.

\emph{(iii) Gauging hyperbaryon number: anomaly bookkeeping.}
We take $U(1)_C$ to be gauged hyperbaryon number,
$U(1)_C\equiv U(1)_{\mathcal B}$. Table~\ref{tab:SU4anom} lists the
anomalies involving $U(1)_C$. Each entry is the sum of the contributions of
$\psi$ and $\tilde\psi$. Because the two have opposite $U(1)_C$ charges and
conjugate gauge representations, every anomaly involving \emph{gauged}
currents only cancels between them. These are the hypercolor, electroweak,
cubic and gravitational anomalies, so $U(1)_C$ can be gauged consistently.
The only anomalies that survive involve the \emph{chiral} flavor
symmetries $SU(4)_L$ and $SU(4)_R$. They are not gauge anomalies, since
these symmetries are global, and they come with opposite signs:
\begin{eqnarray}\nonumber
\kappa_L&=&+q\,N_{\rm HC},\qquad\kappa_R=-q\,N_{\rm HC},\\
\Theta&=&q\,N_{\rm HC}\bigl[c_2(F_L)-c_2(F_R)\bigr].
\end{eqnarray}
This is the non-trivial 2-group of Sec.~\ref{sec:primer}, with
$\kappa=q\,N_{\rm HC}$.

\begin{table}[t]
\caption{Anomalies involving $U(1)_C\equiv U(1)_{\mathcal B}$ in the
$SU(4)\times SU(4)/SU(4)$ model. $T$ denotes the Dynkin index of the
relevant representation. Each entry sums over the $N_{\rm HC}$
hypercolor components and the four flavors, with $Y=0$ for $\psi_{1,2}$
and $Y=\pm\tfrac12$ for $\psi_{3,4}$; the $\tilde\psi$ carry the
opposite charges. The $U(1)_C^2U(1)_Y$ entries vanish separately because
$Y$ is traceless on the four flavors.}
\label{tab:SU4anom}
\begin{ruledtabular}
\begin{tabular}{lccc}
Anomaly & $\psi$ & $\tilde\psi$ & total\\
\hline
$U(1)_C\,SU(N_{\rm HC})^2$ & $4qT$ & $-4qT$ & $0$\\
$U(1)_C\,SU(2)_W^2$ & $qN_{\rm HC}T$ & $-qN_{\rm HC}T$ & $0$\\
$U(1)_C\,U(1)_Y^2$ & $qN_{\rm HC}/2$ & $-qN_{\rm HC}/2$ & $0$\\
$U(1)_C^2\,U(1)_Y$ & $0$ & $0$ & $0$\\
$U(1)_C^3$ & $4N_{\rm HC}q^3$ & $-4N_{\rm HC}q^3$ & $0$\\
$U(1)_C$--grav & $4N_{\rm HC}q$ & $-4N_{\rm HC}q$ & $0$\\
\hline
$U(1)_C\,SU(4)_L^2$ & $qN_{\rm HC}$ & $0$ & $+qN_{\rm HC}$\\
$U(1)_C\,SU(4)_R^2$ & $0$ & $-qN_{\rm HC}$ & $-qN_{\rm HC}$
\end{tabular}
\end{ruledtabular}
\end{table}

\emph{(iv) The vacuum and the pNGBs.}
As in QCD, strong hypercolor dynamics produces the condensate
$\langle\tilde\psi\psi\rangle\neq0$, which breaks
$SU(4)_L\times SU(4)_R\to SU(4)_V$. The condensate is a hypercolor singlet
and carries zero hyperbaryon number, so $U(1)_C$ remains unbroken and its
photon remains massless. The 15 Goldstone bosons fill the adjoint of
$SU(4)_V$ and can be collected in a Hermitian $4\times4$ matrix
$\Pi=\pi^aT^a$. Under $SU(2)_L\times SU(2)_R$ it decomposes as
\begin{equation}
\Pi=\begin{pmatrix}
(\mathbf 3,\mathbf 1)\oplus(\mathbf 1,\mathbf 1) & \Phi\\
\Phi^\dagger & (\mathbf 1,\mathbf 3)
\end{pmatrix},
\end{equation}
i.e.\
$\mathbf{15}=(\mathbf3,\mathbf1)\oplus(\mathbf1,\mathbf3)\oplus
(\mathbf1,\mathbf1)\oplus2\times(\mathbf2,\mathbf2)$. The diagonal blocks
contain an $SU(2)_W$ triplet, an $SU(2)_R$ triplet and a singlet, the
latter along the generator $\mathrm{diag}(1,1,-1,-1)$. The off-diagonal
block $\Phi$ is a complex $2\times2$ matrix, i.e.\ $8$ real fields,
corresponding to the mesons $\tilde\psi^a\psi_b$ with $a\in\{1,2\}$ and
$b\in\{3,4\}$. It transforms as a $(\mathbf 2,\mathbf 2)$ with each index
carried by one flavor block, so its real and imaginary parts form two
real bidoublets. Since $Y=T^3_R$, each bidoublet contains one
$SU(2)_W$ doublet with $Y=\tfrac12$. These are the two Higgs doublets of
the model. Electroweak symmetry is broken when the vacuum is misaligned
along these directions.

\emph{(v) What the 2-group implies.}
Since $U(1)_C$ is gauged and $\Theta\neq0$, the theory carries the 2-group
$[SU(4)_L\times SU(4)_R]^{(0)}\times_\Theta U(1)^{[1]}_m$. The constraint
of Sec.~\ref{sec:constraint} now restricts the possible vacua with a massless
$U(1)_C$ photon. The condensate pattern $SU(4)_L\times SU(4)_R\to SU(4)_V$
is allowed, because for a diagonal generator $T=(t,t)$ the two chiral
contributions cancel, $qN_{\rm HC}(\tr t^2-\tr t^2)=0$. The same holds for
every misaligned vacuum, which is conjugate to the diagonal. By contrast,
the following candidate vacua are excluded, unless massless
$U(1)_C$-charged fermions are present:
\begin{itemize}
\item the chirally symmetric phase, $H=SU(4)_L\times SU(4)_R$;
\item any pattern that leaves a chiral subgroup unbroken, e.g.\
$SU(4)_L\times SU(4)_R\to SU(3)_L\times SU(3)_R\times\cdots$;
\item the pattern $SU(4)_L\times SU(4)_R\to SO(4)_L\times SO(4)_R$ discussed
above, which is not excluded by the cubic anomalies alone.
\end{itemize}

\emph{(vi) The role of $N_{\rm HC}$.}
The only escape from these conclusions is option~(b): massless
hyperbaryons that carry the anomaly themselves. Whether this is possible
depends on the number of hypercolors. For $N_{\rm HC}=3$ the model is QCD
with four flavors, and 't~Hooft's analysis
\cite{tHooft:1979rat,Frishman:1980dq} shows, under its standard
assumptions, that massless three-hyperfermion baryons cannot match the
$SU(4)_L^3$ anomalies, and with four flavors the theory lies far below
the conformal window, so a conformal phase is not available either.
Option~(b) is then excluded, and a massless $U(1)_C$
photon \emph{requires} a vacuum on which $\Theta$ vanishes, such as the
composite-Higgs vacuum. For other values of $N_{\rm HC}$ this conclusion
requires a separate anomaly-matching analysis. For even $N_{\rm HC}$ the
hyperbaryons are bosons, so option~(b) cannot be realized by massless
composite fermions, and with $N_f=4$ fundamental flavors the theory again
lies far below the conformal window.

\emph{(vii) SM fermion masses and the choice of $U(1)_C$.} Throughout, the
SM fermions are neutral under $U(1)_C$, so the $U(1)_C$ photon mediates no
long-range force between ordinary matter. This is compatible with SM
fermion masses generated by four-fermion operators of the form
$(\tilde\psi\psi)(\bar q_L\,u_R)/\Lambda_{\rm UV}^2$, as in
Ref.~\cite{Ma:2015gra}, since $\tilde\psi\psi$ carries no hyperbaryon
number. 

The four-fermion mechanism works well for the light SM fermions, whose
small Yukawa couplings allow a high scale $\Lambda_{\rm UV}$. For the
top quark, with $y_t\simeq1$, it would require $\Lambda_{\rm UV}$ close
to $m_*$, and the same ultraviolet physics would then generate
flavor-changing four-quark operators in conflict with flavor bounds.
For this reason the top quark is usually given a mass through
\emph{partial compositeness}: the elementary fields $q_L$ and $t_R$ mix
linearly with composite fermionic operators $\mathcal O_q$ and
$\mathcal O_t$, the top partners,
\begin{equation}
\mathcal L\supset\lambda_q\,\bar q_L\mathcal O_q
+\lambda_t\,\bar t_R\mathcal O_t ,
\end{equation}
so that the physical top is a mixture of elementary and composite
states, with $y_t\sim\lambda_q\lambda_t/g_*$. Each operator
$\mathcal O_{q,t}$ must carry exactly the gauge quantum numbers of the
field it mixes with: it must be a fermion, a $SU(3)_c$ color triplet, and, since
the SM fermions are $U(1)_C$-neutral, it must also be neutral under
$U(1)_C$.

In the model above, none of the composite fermions qualify. The
natural candidates are the hyperbaryons $\psi^{N_{\rm HC}}$, which are
fermions only for odd $N_{\rm HC}$. They are $SU(3)_c$ color singlets, since the
hyperfermions carry only electroweak charges, and they carry $U(1)_C$
charge $\kappa$, so a linear coupling to the neutral top would be
forbidden by $U(1)_C$ gauge invariance even if they were colored.

Partial compositeness therefore requires additional constituents. Assuming $N_{\rm HC}=3$, colored hyperfermions (under $SU(N_{\rm HC})$)
$\chi$ and $\tilde\chi$, in the $\mathbf3$ and $\bar{\mathbf3}$ of
$SU(3)_c$, are added, and the top partners are hypercolor singlets of
the form $\psi\chi\chi$. A gauged $U(1)_C$ that acts on both sectors
must then satisfy three conditions:
\begin{itemize}
\item[(a)] the top partners must be neutral, $q_\psi+2q_\chi=0$;
\item[(b)] the $U(1)_C$--$SU(3)_c^2$ gauge anomaly must vanish, which
requires the colored hyperfermions to be vectorlike under $U(1)_C$,
$q_{\tilde\chi}=-q_\chi$;
\item[(c)] the $U(1)_C$--$G_{\rm HC}^2$ gauge anomaly must vanish.
\end{itemize}
Since  $\psi$ is in a complex representation with a
conjugate partner $\tilde\psi$, as in the QCD-like model we are considering, the
choice $q_{\tilde\psi}=-q_\psi$ cancels the hypercolor anomaly, and all
three conditions are satisfied by
\begin{equation}
q_{\tilde\psi}=-q_\psi,\qquad q_\chi=-q_{\tilde\chi}=-\frac{q_\psi}{2}.
\end{equation}
The conjugate top partners $\tilde\psi\tilde\chi\tilde\chi$ are then
neutral as well. A gaugeable $U(1)_C$ compatible with top partners thus exists, but it is
a combination of $\psi$- and $\chi$-numbers rather than hyperbaryon
number alone. It therefore also acts on the $SU(3)_c$-colored
hyperfermions $\chi$ and $\tilde\chi$. Its mixed anomaly with $SU(3)_c$
itself vanishes by condition (b), but it has additional mixed anomalies
with the global flavor symmetry of the $\chi$ sector. This flavor group
contains the axial rotations of $\chi$ and $\tilde\chi$, and the
$U(1)_X$ that acts on $\chi$ and $\tilde\chi$ with opposite charges and
combines with $T^3_R$ into hypercharge, $Y=T^3_R+X$, so that the top
partners carry the hypercharges of $q_L$ and $t_R$. These new
coefficients enlarge the 2-group beyond the electroweak structure
analyzed in this paper. Our analysis covers the electroweak sector only;
in a complete model with top partners, the contributions of the
$SU(3)_c$-colored sector would have to be included.

\paragraph{Eaten Goldstones and the $U(1)_C$ photon.}
With $U(1)_C\equiv U(1)_{\mathcal B}$, every pNGB is a $\tilde\psi\psi$
meson and therefore carries zero hyperbaryon number. Only hyperbaryons,
$\sim\psi^{N_{\rm HC}}$, are charged, and their masses are of order $m_*$.
The absence of light charged states is therefore not an additional input:
it follows from the vectorlike structure of the UV theory. In particular,
the longitudinal electroweak bosons are $U(1)_C$-neutral. In the reference
vacuum, $SU(2)_W\subset H_0$ eats nothing. In the misaligned vacuum
$H_\theta$, three pNGBs are eaten and become $W^\pm_L$ and $Z_L$, with
$m_W\sim gf\sin\theta$ up to model-dependent factors. The remaining pNGBs,
including the physical Higgs, stay in the spectrum. In the
Goldstone-equivalence regime $m_W\ll E\ll m_*$, the eaten pNGBs \emph{are}
the longitudinal $W$ and $Z$. Their neutrality implies that the $U(1)_C$
photon has no minimal coupling to $W_L$ and $Z_L$. It interacts with the
longitudinal sector only through multipolar operators, such as
$F^C_{\mu\nu}F^{C\,\mu\nu}(\partial\Pi)^2$, and through the anomalous
vertex of Eq.~\eqref{eq:aJ}. Since here $U(1)_C$ couples to the strong
sector through a gauged current, the multipolar coefficients are
controlled by $e_C$; in a Remedios realization they would instead be of
order $g_*^2/m_*^4$ (Sec.~\ref{sec:remedios}).

\subsection{Phenomenological signatures}
\label{sec:pheno}

When option (a) is realized, the 2-group is carried in the IR by the
coupling
\begin{equation}
S_{\rm IR}\supset\kappa\,e_C\int d^4x\;a_\mu^C\,J^\mu_{\rm GW},
\label{eq:aJ}
\end{equation}
where $a_\mu^C$ is the $U(1)_C$ gauge field and $J^\mu_{\rm GW}$ is the Goldstone--Wilczek (Skyrme) current
\cite{Goldstone:1981kk,Witten:1983tw,Berean-Dutcher:2025ohp}, normalized to unit charge for a
Skyrmion, and $a_\mu^C$ is canonically normalized. For fundamental
hyperfermions a Skyrmion is a hyperbaryon, whose $U(1)_C$ charge is
$q\,N_{\rm HC}=\kappa$, so the coefficient is fixed by the UV anomaly.
As shown in Appendix~\ref{app:GW}, this coupling is the unique
$U(1)_C$-invariant way for the Goldstone bosons to realize the 2-group. Note
that this coupling is topological: it is normalized by the \emph{charge}
coupling $e_C$, not by the multipole strength $g_*$.
Expanding $U=\exp(2i\pi^aT^a/f)$ with $\tr_{\rm F} T^aT^b=\delta^{ab}/2$,
where $f$ is normalized by the kinetic term
\begin{equation}
\mathcal L_{\rm kin}=\frac{f^2}{4}\,\tr\bigl(D_\mu U^\dagger D^\mu U\bigr),
\label{eq:Lkin}
\end{equation}
so that the $\pi^a$ are canonically normalized and $v=f\sin\theta$, and using
the fact that only the totally antisymmetric part
$\tfrac{i}{4}f^{abc}$ of $\tr_{\rm F} T^aT^bT^c$ survives the contraction with
$\epsilon^{\mu\nu\rho\sigma}$,
\begin{align}
J^\mu_{\rm GW}&=\frac{1}{24\pi^2}\epsilon^{\mu\nu\rho\sigma}
\tr\bigl(U^\dagger\partial_\nu U\,U^\dagger\partial_\rho U\,
U^\dagger\partial_\sigma U\bigr)\nonumber\\
&=\frac{f^{abc}}{12\pi^2f^3}\,\epsilon^{\mu\nu\rho\sigma}
\partial_\nu\pi^a\partial_\rho\pi^b\partial_\sigma\pi^c+\dots
\label{eq:JGW}
\end{align}
 Three consequences follow.

\paragraph{1. Stable $U(1)_C$-charged hyperbaryons.}
We now discuss the heavy states that carry $U(1)_C$ charge, their
electric charges, and the resulting cosmological constraints. We work
with the $SU(4)\times SU(4)/SU(4)$ example and fundamental hyperfermions.

\emph{(a) $U(1)_C$ charge and stability.}
The only states charged under $U(1)_C\equiv U(1)_{\mathcal B}$ are those
with non-zero hyperbaryon number. The lightest of them are the
hyperbaryons $\mathcal B\sim\psi^{N_{\rm HC}}$, made of $N_{\rm HC}$
hyperfermions contracted with the hypercolor $\epsilon$-tensor, with mass
$m_{\mathcal B}\sim m_*$. Each hyperfermion carries charge $q$, so a
hyperbaryon carries $U(1)_C$ charge
\begin{equation}
Q_C(\mathcal B)=q\,N_{\rm HC}=\kappa ,
\end{equation}
which is precisely the anomaly coefficient. This is not a coincidence. In
the IR, the coupling~\eqref{eq:aJ} attaches $U(1)_C$ charge $\kappa$ to the
Skyrmion, which is the hyperbaryon, so the 2-group fixes the charge of the
lightest $U(1)_C$-charged state directly in terms of UV data. Because
$U(1)_C$ is an exact gauge symmetry, the total $U(1)_C$ charge is
conserved, and the lightest hyperbaryon cannot decay: every lighter state
(the pNGBs, the $U(1)_C$ photon and all SM particles) is neutral. Note that
this stability is stronger than the one provided by an accidental global
hyperbaryon number. A global symmetry could be violated by higher-dimensional
operators or gravitational effects, whereas a gauged charge cannot.

\emph{(b) Electric charge: a selection rule.} Besides their $U(1)_C$
charge, the hyperbaryons carry electric charge, inherited from the
electroweak charges of their constituents. In the embedding of the
Example we are studying, $\psi_{1,2}$ form an $SU(2)_W$ doublet with $Y=0$, while
$\psi_3$ and $\psi_4$ are $SU(2)_W$ singlets with $Y=+\tfrac12$ and
$Y=-\tfrac12$. The electric charge $Q=T^3_W+Y$ therefore acts on the four
flavors as\footnote{The existence of such fractionally charged particles can tell us about the UV completion of the Standard Model (SM), and may also answer the intriguing question about the fate of the SM $\mathbb Z_6^{[1]}$ 1-form symmetry \cite{Koren:2024xof}.}
\begin{equation}
Q=\mathrm{diag}\bigl(+\tfrac12,\,-\tfrac12,\,+\tfrac12,\,-\tfrac12\bigr),
\end{equation}
so that \emph{every} hyperfermion, and every antihyperfermion, has
electric charge $\pm\tfrac12$. As already noted in
Ref.~\cite{Ma:2015gra}, this leads to fractionally charged
hyperbaryons. It is independent of whether hyperbaryon number is gauged.

This has a simple consequence for the electric charge of any
hypercolor-singlet state. Consider a state containing $n_\psi$
hyperfermions and $n_{\bar\psi}$ antihyperfermions. Its hyperbaryon
number is $B=(n_\psi-n_{\bar\psi})/N_{\rm HC}$, and its electric charge is
a sum of $n_\psi+n_{\bar\psi}$ terms, each equal to $\pm\tfrac12$. A sum
of an even number of such terms is an integer, while a sum of an odd
number is a half-integer. Since $n_\psi+n_{\bar\psi}$ and
$n_\psi-n_{\bar\psi}=B\,N_{\rm HC}$ have the same parity, $2Q$ has the
parity of $B\,N_{\rm HC}$. For odd $N_{\rm HC}$ this gives the selection
rule
\begin{equation}
(-1)^{2Q}=(-1)^{B}.
\label{eq:selrule}
\end{equation}
Mesons and pNGBs, with $B=0$, therefore have integer electric charge, as
found above. Every state with odd $B$, and in particular every
hyperbaryon, has half-integer electric charge. The hyperbaryons are made
of $N_{\rm HC}$ hyperfermions, so their charges range from
$-N_{\rm HC}/2$ to $+N_{\rm HC}/2$ in half-integer steps. For example, for
$N_{\rm HC}=3$ the hyperbaryon $\psi_1\psi_1\psi_2$ has
$Q=\tfrac12+\tfrac12-\tfrac12=\tfrac12$, and the allowed charges are
$Q\in\{\pm\tfrac12,\pm\tfrac32\}$. In particular, no hyperbaryon is
electrically neutral, since a sum of an odd number of terms
$\pm\tfrac12$ never vanishes.

This gives a second, independent reason for stability. All SM
particles, and all mesons of the strong sector, have integer electric
charge. A decay of the lightest half-integer-charged state into such
particles would change the total charge by a half-integer, so it is
forbidden by electric-charge conservation alone, whether or not
$U(1)_C$ is gauged. For the same reason, the fractional charge cannot be
screened: a hyperbaryon bound to electrons or nuclei still has
half-integer total charge, so it remains detectable as a fractionally
charged particle in ordinary matter.

\emph{(c) Cosmological consequences.}
Because $U(1)_C$ is an unbroken gauge symmetry with a massless photon,
the universe must be neutral under it. In a closed universe this follows
from Gauss's law; in a spatially flat or open universe it follows from
homogeneity and isotropy, since a uniform charge density would require an
electric field that cannot be both homogeneous and isotropic. Moreover,
unlike a global baryon number, a gauge charge cannot be generated by any
local dynamics. Neutrality does not by itself forbid a hyperbaryon
asymmetry, which could be compensated by other $U(1)_C$-charged species,
as the electron density compensates the baryon asymmetry in
electromagnetism. In the minimal model, however, hyperbaryons and their
antiparticles are the only $U(1)_C$-charged states, so neutrality forces
$n_{\mathcal B}=n_{\bar{\mathcal B}}$. The relic is therefore
\emph{symmetric}. This is a genuine consequence of gauging: with a global
hyperbaryon number, the hyperbaryons could form asymmetric dark matter,
as suggested in Ref.~\cite{Ma:2015gra}, whereas a gauged $U(1)_C$ with a
massless photon excludes this possibility. The abundance is set by freeze-out of
$\mathcal B\bar{\mathcal B}$ annihilation. Annihilation into pNGBs and
$U(1)_C$ photons proceeds through the strong hypercolor interaction and,
as for $p\bar p$ annihilation in QCD, is close to the s-wave unitarity
limit, $\langle\sigma v\rangle\simeq c\,4\pi/m_{\mathcal B}^2$ with
$c=\mathcal O(1)$. The standard freeze-out estimate, with
$x_f=m_{\mathcal B}/T_f\simeq30$ and $g_*=106.75$, gives, for
hyperbaryons and antihyperbaryons combined\footnote{Freeze-out occurs when the annihilation rate equals the Hubble
rate, $n_{\rm eq}(T_f)\langle\sigma v\rangle\simeq H(T_f)$, with
$n_{\rm eq}=g\,(m_{\mathcal B}T/2\pi)^{3/2}e^{-m_{\mathcal B}/T}$ and
$H=1.66\sqrt{g_*}\,T^2/M_{\rm Pl}$. This gives
$x_f=\ln\bigl[0.038\,g\,M_{\rm Pl}\,m_{\mathcal B}\langle\sigma v\rangle/
\sqrt{g_*x_f}\bigr]$. With $\langle\sigma v\rangle=c\,4\pi/m_{\mathcal B}^2$,
$g=2$ and $g_*=106.75$, its solution varies between $x_f\simeq30$ and
$34$ for $m_{\mathcal B}=3$--$30$~TeV and $c=1$--$10$, because $x_f$
depends only logarithmically on these parameters. The value is somewhat
larger than for a standard WIMP, $x_f\simeq20$--$25$, because the
annihilation cross section is close to the unitarity limit.},
\begin{equation}
\Omega_{\mathcal B}h^2\simeq\frac{4\times10^{-3}}{c}
\left(\frac{m_{\mathcal B}}{10~\mathrm{TeV}}\right)^2,
\label{eq:Omegafo}
\end{equation}
where $h\approx 0.67$ is the Hubble parameter in units of 100 km/s/Mpc.
 This is small compared with the dark-matter density, but enormous compared with the
bounds on fractionally charged particles in matter. Millikan-type
searches in bulk matter limit their
concentration to below roughly $10^{-22}$ per nucleon\footnote{However, such a tight bound should be interpreted carefully; see, e.g.\cite{Dunsky:2019api,Koren:2025utp} for a much relaxed bound $\sim 10^{-10}$ to $10^{-16}$.}~\cite{Halyo:1999wq,Perl:2009zz,Langacker:2011db}. Relating these terrestrial
limits to the cosmic abundance requires assumptions about how heavy
charged relics are captured and retained in matter, but no plausible
depletion bridges fifteen orders of magnitude, and a thermal population
of half-integer-charged hyperbaryons is excluded.

\emph{(d) A bound on the reheating temperature.}
The simplest way out is that hyperbaryons were never thermally produced.
This can be made quantitative. If the universe reheats to a temperature
$T_{\rm RH}$ below the freeze-out temperature, hyperbaryons are produced
only out of equilibrium, through inverse annihilation of pNGBs and SM
particles. Integrating the Boltzmann equation from
$x_{\rm RH}=m_{\mathcal B}/T_{\rm RH}$, with the cross section above,
gives the yield of hyperbaryons and antihyperbaryons
\begin{equation}
Y_{\mathcal B+\bar{\mathcal B}}\simeq\lambda
\left(\frac{0.145\,g}{g_*}\right)^2x_{\rm RH}\,e^{-2x_{\rm RH}},
\label{eq:freezein}
\end{equation}
where $\lambda=\sqrt{\pi g_*/45}\,M_{\rm Pl}\,m_{\mathcal B}
\langle\sigma v\rangle$ and $g=2$ is the number of spin states of each
species. Because the
yield falls as $e^{-2x_{\rm RH}}$, the bound on the reheating temperature
depends only logarithmically on the experimental limit. Requiring a
concentration $n_{\mathcal B}/n_b$ below $10^{-20}$ to $10^{-22}$, we
find numerically
\begin{equation}
T_{\rm RH}\lesssim\frac{m_{\mathcal B}}{50\text{--}55},
\label{eq:TRH}
\end{equation}
i.e.\ $T_{\rm RH}\lesssim55$--$60$, $190$--$200$ and $570$--$610$~GeV for
$m_{\mathcal B}=3$, $10$ and $30$~TeV, where the range covers these
limits and $c$ between $1$ and $10$. For
$m_{\mathcal B}\sim10$~TeV the reheating temperature must therefore be of
order the electroweak scale or below, which excludes standard high-scale
leptogenesis and requires baryogenesis at or below the electroweak scale.
The bound~\eqref{eq:TRH} assumes instantaneous reheating. During
non-instantaneous reheating the maximum temperature exceeds $T_{\rm RH}$,
and the bound applies to that maximum temperature, up to a dilution
factor from the subsequent entropy production that changes it only
logarithmically. This is a non-trivial cosmological constraint on
composite Higgs models with gauged hyperbaryon number and odd
$N_{\rm HC}$.

\emph{(e) Ways out, and their costs.}
The selection rule~\eqref{eq:selrule} follows from two inputs, the
electroweak charges of the hyperfermions and the parity of $N_{\rm HC}$.
Changing either removes the fractional charges; both options were
already proposed in Ref.~\cite{Ma:2015gra}.

(i) \emph{Shifting the hypercharge.} Similar to Ref.~\cite{Ma:2015gra},
one can assign all hyperfermions a
common additional charge, $Y=T^3_R+X$ with $X=+x$ on $\psi$ and $-x$ on
$\tilde\psi$. This shifts the electric charge of a hyperbaryon by
$N_{\rm HC}\,x$ and leaves mesons untouched, since $x$ cancels between
$\psi$ and $\tilde\psi$. The choice $x=1/(2N_{\rm HC})$ makes all
hyperbaryon charges integer while leaving the pNGB sector, including the
Higgs doublets, unchanged. Electrically neutral hyperbaryons then exist,
including complete electroweak singlets with $Q=Y=0$ and zero isospin. For
$N_{\rm HC}=3$ an example is the isosinglet combination of
$\psi_1\psi_2\psi_4$, the analog of the $\Lambda$ baryon of QCD. Such a
state has no tree-level coupling to the $Z$ and evades direct-detection
bounds from $Z$ exchange. Whether it is the lightest hyperbaryon depends on
the electroweak mass splittings within the multiplet. The price is that
hypercharge now contains a component along hyperbaryon number. The
one-loop kinetic mixing between $U(1)_C$ and $U(1)_Y$, which is
proportional to $\sum q_C\,Y$, no longer vanishes (see item~3). After
diagonalizing the kinetic terms, hyperbaryons acquire a small electric
millicharge, which is constrained by searches for millicharged particles.

(ii) \emph{Even $N_{\rm HC}$.} For even $N_{\rm HC}$, every state with
$B\neq0$ contains an even number of hyperfermions. Hyperbaryons are then
bosons with integer electric charge, and neutral states exist. This choice
has a further consequence for the constraint of
Sec.~\ref{sec:constraint}. All $U(1)_C$-charged states are bosons, so
option~(b) cannot be realized by massless composite fermions; with $N_f=4$
fundamental flavors the theory lies far below the conformal window, so a
conformal phase is not available either, and a massless $U(1)_C$ photon then requires a vacuum with
$\Theta|_H=0$ without any further anomaly-matching analysis.

\emph{(f) Hyperbaryons as dark matter?}
Even when a neutral hyperbaryon exists, it is unlikely to be the dominant
dark matter. Its thermal abundance~\eqref{eq:Omegafo} is a fraction
$f_{\mathcal B}\simeq0.03\,c^{-1}(m_{\mathcal B}/10~\mathrm{TeV})^2$ of the
observed density, so that it could saturate it only for
$m_{\mathcal B}\gtrsim50$~TeV. It carries $U(1)_C$ charge $\kappa$ and
therefore experiences a long-range self-interaction with fine-structure
constant $\alpha_C=\kappa^2e_C^2/4\pi$, as dark matter charged under a
massless dark photon \cite{Ackerman:2008kmp,Agrawal:2016quu}. Bounds on such long-range self-interactions from halo shapes and the
Bullet Cluster assume that the
charged species makes up most of the dark matter, and do not apply to a
subdominant component with $f_{\mathcal B}\ll1$, provided that the reheating temperature allows them to
be produced in the first place.

\paragraph{2. Anomalous couplings of the $U(1)_C$ photon.}
With the electroweak fields switched on, the gauged current in
Eq.~\eqref{eq:aJ} also contains terms linear in the electroweak field
strengths. They give the leading anomalous vertex, the analog of the
$\omega\pi^0\gamma$ coupling of QCD (see Appendix \ref{app:GW}),
\begin{equation}
\mathcal L\supset\frac{\kappa\,e_C\,g_V}{4\pi^2f}\,
\tr\bigl(T^aT_V\bigr)\,\pi^a f^C_{\mu\nu}\widetilde V^{\mu\nu},
\label{eq:etaaV}
\end{equation}
where $T_V$ is the generator gauged by $V\in\{W^i,B\}$ with coupling
$g_V$. Its coefficient follows from the anomaly of the axial currents
with the two vector currents $J_C$ and $J_V$, and is fixed by the same
$\kappa$ as Eq.~\eqref{eq:aJ}. In the $SU(4)\times SU(4)/SU(4)$ model in the
reference vacuum $\theta=0$, only the pNGBs along electroweak generators couple: the
$(\mathbf3,\mathbf1)$ triplet $\eta_L^i$ to $f^C\widetilde W^i$ and the
neutral component $\eta_R^3$ of the $(\mathbf1,\mathbf3)$ triplet to
$f^C\widetilde B$, each with coefficient $\kappa e_Cg_V/8\pi^2f$. The
singlet, the Higgs bidoublets and $\eta_R^\pm$ do not couple, and there
is no $\eta\,a^Ca^C$ vertex, since $\tr T^a=0$. After electroweak
symmetry breaking both neutral states, $\eta_L^3$ and $\eta_R^3$, couple
to $a^C\gamma$ with strength $e$, and to $a^CZ$, while the charged
$\eta_L^\pm$ couple to $a^CW^\mp$.

The pNGB fields also enter $J_{\rm GW}$ cubically, and
Eq.~\eqref{eq:JGW} gives a contact interaction
\begin{equation}
\mathcal L\supset\frac{\kappa\,e_C}{12\pi^2f^3}\,f^{abc}\,
\epsilon^{\mu\nu\rho\sigma}a_\mu^C\,\partial_\nu\pi^a\partial_\rho\pi^b
\partial_\sigma\pi^c .
\end{equation}
It is the analog of the $\omega\pi\pi\pi$ vertex of hidden-local-symmetry
models of QCD \cite{Fujiwara:1984mp}, with $\omega$ replaced by a
\emph{massless} gauge boson. The amplitudes grow as
$\kappa e_C E^3/(12\pi^2f^3)$, and the coefficient is quantized. Since it
involves the charge coupling $e_C$, while the multipolar interactions are
controlled by how the photon couples to the strong sector (by $g_*$ in
Remedios, Sec.~\ref{sec:remedios}), the two can be measured
independently: the ratio of the anomalous vertex to the photon's charge
coupling determines the integer $\kappa$, a direct probe of the UV fermion
content. In
$SU(4)\times SU(4)/SU(4)$, the Higgs
bidoublets correspond to block-off-diagonal generators of $SU(4)$. The
commutator of two block-off-diagonal generators is block-diagonal, so
$f^{abc}$ vanishes when all three pNGBs lie in the bidoublets\footnote{The Higgs bidoublets correspond to the block-off-diagonal generators of
$SU(4)$, which mix the flavor blocks $(\psi_1,\psi_2)$ and
$(\psi_3,\psi_4)$. The product, and hence the commutator, of two
block-off-diagonal matrices is block-diagonal, so
$f^{abc}=-2i\,\tr([T^a,T^b]T^c)$ vanishes when all three generators are
block-off-diagonal, since the trace in this case is taken over a block-off-diagonal matrix.}. The vertex
therefore always involves at least one non-Higgs pNGB, e.g.\ the
$(\mathbf3,\mathbf1)$, $(\mathbf1,\mathbf3)$ or singlet. In particular, the
anomaly induces no $a^C W_LW_LZ_L$-type contact vertex. The leading
anomalous channels with longitudinal electroweak bosons are of the form
$a^C\,W_L^+W_L^-\,\eta$ and $a^C\,Z_L\,h\,\eta$, where $\eta$ is a triplet or
singlet pNGB with a mass of a few hundred GeV generated by electroweak loops or by the hyperfermion masses. In the misaligned vacuum, the field basis is rotated by
$\Omega_\theta$, so the precise surviving vertices depend on $\theta$.

Since $a_\mu^C$ does not couple to quarks or gluons, it can be probed at
colliders only through the decays of pNGBs into the invisible $U(1)_C$
photon. The leading channel follows from Eq.~\eqref{eq:etaaV},
\begin{equation}
\Gamma(\eta^0\to a\gamma)=\frac{(\kappa e_Ce)^2}{512\pi^5}\,
\frac{m_\eta^3}{f^2}\simeq6\times10^{-7}(\kappa e_C)^2
\Bigl(\frac{m_\eta}{f}\Bigr)^2m_\eta ,
\label{eq:Gamma2}
\end{equation}
for each neutral triplet state, $\eta^0=\eta_L^3,\eta_R^3$, together with $\eta^0\to aZ$ and
$\eta_L^\pm\to aW^\pm$, suppressed by the phase-space factor
$(1-m_V^2/m_\eta^2)^3$. These are the only anomalous decays of the triplets,\footnote{The
ordinary Wess--Zumino--Witten decays into pairs of electroweak gauge
bosons, the analogs of $\pi^0\to\gamma\gamma$, exist independently of
$U(1)_C$ and are proportional to
$N_{\rm HC}\tr\bigl(T^a\{T_V,T_{V'}\}\bigr)$. In the reference vacuum
this factor vanishes for the triplets, since $SU(2)$ has no symmetric
invariant and $T_L^i$ and $T^3_R$ act on different flavor blocks, and is
non-zero only for the singlet along $\mathrm{diag}(1,1,-1,-1)$, which in
turn does not couple through Eq.~\eqref{eq:etaaV}.}
and their electroweak pair production, $pp\to\eta_L^+\eta_L^-$ and
$\eta_L^\pm\eta_L^3$, leads to $W^+W^-$, $W^\pm\gamma$ or $W^\pm Z$ plus
missing energy.

The three-pNGB vertex is subleading. For massless final states it gives
\begin{equation}
\Gamma(\eta\to\pi\pi\,a)\simeq9.4\times10^{-6}\,
\bigl(f^{\eta\pi\pi}\bigr)^2
\left(\frac{\kappa e_C}{12\pi^2}\right)^2\frac{m_\eta^7}{f^6},
\label{eq:Gamma3}
\end{equation}
where the numerical factor includes the $3!$ equivalent contractions of
the totally antisymmetric vertex. For $m_\eta\simeq f$ and
$f^{\eta\pi\pi}=\mathcal O(1)$ this is
$\sim7\times10^{-10}(\kappa e_C)^2m_\eta$, about $10^{-3}$ of
Eq.~\eqref{eq:Gamma2}, and further suppressed by $(m_\eta/f)^4$ for
$m_\eta<f$. For the singlet, which does not couple through
Eq.~\eqref{eq:etaaV}, it competes with the
Wess--Zumino--Witten decays into pairs of electroweak gauge bosons\footnote{These couplings are
$\propto N_{\rm HC}\,g_Vg_{V'}\,\eta\,V_{\mu\nu}\widetilde V'^{\mu\nu}/(16\pi^2 f)$
with $V,V'\in\{W,Z,\gamma\}$, leading to narrow resonances in the
$\gamma\gamma$, $Z\gamma$, $ZZ$ and $W^+W^-$ channels.},
$\Gamma\sim10^{-6}\,m_\eta$ for $m_\eta\sim f\sim1$~TeV. The branching
ratio, $\sim7\times10^{-4}(\kappa e_C)^2(m_\eta/f)^4$, is small for
$m_\eta\lesssim f$; observing it would require dedicated searches for
pNGB decays with missing energy.

\paragraph{3. Kinetic mixing and dark radiation.}
Kinetic mixing $\epsilon\,F^C_{\mu\nu}F_Y^{\mu\nu}$ is controlled by the
correlator $\langle J_CJ_Y\rangle$ of the two currents. When hypercharge
sits entirely inside $SU(N_f)_V$, as for $Y=T^3_R$ in the Example we are
considering, $J_C$ is an $SU(N_f)_V$ singlet while $J_Y$ lies in the
adjoint, so this correlator vanishes in the $SU(N_f)_V$-symmetric limit.
At one loop, the mixing is proportional to $\sum q_C\,Y$ over Weyl
hyperfermions, which is $2q\,\dim R\,\tr_{N_f}Y=0$. A non-zero
$\epsilon$ requires custodial breaking that distinguishes $\psi_3$ from
$\psi_4$, which carry $Y=\pm\tfrac12$ and are exchanged by a custodial
$SU(2)_R$ reflection that maps $Y\to-Y$, either in their masses or in
their interactions. If their masses are non-degenerate, finite threshold
corrections weighted by $\sum_iq_C^{(i)}Y_i\log m_i^2$, rather than by
the unweighted sum $\sum_iq_C^{(i)}Y_i$, give a non-zero mixing. Even for
degenerate bare masses, the top sector can generate kinetic mixing at higher
loop order: the top Yukawa coupling breaks custodial symmetry explicitly,
and the interactions that generate it communicate this breaking to the
hyperfermions, inducing custodial-breaking corrections to their masses
or interactions. The size and loop order of these effects depend on the
details of the top sector and cannot be determined from the top Yukawa
coupling alone. The mixing is therefore small but not exactly zero. It
is present already at one loop if the hyperfermions carry a common
$U(1)_X$ charge, as in way out~(i) above, since then $\sum q_C\,Y\neq0$.

For a massless $U(1)_C$, any kinetic mixing with hypercharge can be
removed by a field redefinition that leaves the SM fermions neutral and
gives the $U(1)_C$-charged hyperbaryons a small hypercharge admixture,
i.e.\ an electric millicharge on top of their charge from the
hyperfermion constituents. It does not make the $U(1)_C$ photon couple
to ordinary matter.
The $U(1)_C$ photon is thus dark radiation. It is kept in equilibrium
with the pNGB plasma, and through it with the SM, by the decays and
inverse decays $\eta\leftrightarrow a\,V$ of Eq.~\eqref{eq:etaaV}.
Comparing the rate per $U(1)_C$ photon,
$\sum_\eta n_\eta\Gamma(\eta\to aV)/n_a$, summed over the two neutral
and two charged triplet states, to the Hubble rate, and noting that the
triplet pNGBs are heavier than about $100$~GeV, so that their density
is Boltzmann suppressed at the relevant temperatures, we find decoupling
temperatures $T_{\rm dec}\sim3$--$45$~GeV for triplet masses between
$100$~GeV and $1$~TeV, $f=1$--$3$~TeV and $\kappa e_C=0.03$--$1$.
Processes without an on-shell pNGB, such as $\gamma\gamma\to aa$, and
the three-pNGB vertex are much slower. The
result depends only weakly on these parameters, because the rate is
dominated by the exponential pNGB density. A massless $U(1)_C$ that
decouples at these temperatures, mostly between the bottom and $W$ thresholds,
contributes to the effective relativistic degrees of freedom
\begin{equation}
\Delta N_{\rm eff}\simeq\frac{8}{7}\left(\frac{10.75}{g_*(T_{\rm dec})}
\right)^{4/3}\simeq0.07\text{--}0.085,
\end{equation}
provided that the reheating temperature exceeds $T_{\rm dec}$. This is
below the current bound \cite{Planck:2018vyg} and within the projected
reach of CMB-S4 \cite{CMB-S4:2016ple}. If instead
$T_{\rm RH}<T_{\rm dec}$, the $U(1)_C$ photon is never thermalized and
$\Delta N_{\rm eff}$ is negligible.

\section{The Remedios scenario as a case study}
\label{sec:remedios}

We now apply the framework to the Remedios scenario of
Ref.~\cite{Liu:2016idz}. Its defining feature is that transverse vector
bosons couple to the strong sector through their field strengths with
strength $g_*$, while their minimal couplings remain weak. The question we
ask is whether such a vector can carry a non-trivial 2-group with the
flavor symmetry of the strong sector, and what follows if it does.

It is important to be clear from the outset about which vector this is.
In the Remedios extension of the minimal composite Higgs model (MCHM)
\cite{Liu:2016idz}, the Abelian vector with Remedios-strength multipoles
is the hypercharge boson $B_\mu$. Its construction proceeds in two steps.
In the \emph{undeformed} limit $\epsilon'\equiv g'/g_*\to0$, the strong
sector has the symmetry
$[SO(5)\times\widetilde{SU}(2)\times U(1)_X]_{\rm global}\times
[U(1)^4]_{\rm local}$, and $B_\mu$ is the gauge field of a composite
$U(1)$ that is a singlet of the whole flavor group; only heavy
resonances at $m_*$ are charged under $B_\mu$, while the light states,
including the Higgs, are neutral. Turning on $\epsilon'$ \emph{deforms}
this structure: the composite $U(1)$ is identified with the generator
$Y=T_{3R}+X$, which lies inside the flavor group, and the light states
acquire hypercharge, with coupling $g'=\epsilon'g_*$. The physical Remedios vector, whose minimal coupling to the SM through
the covariant derivative has strength $g'$, while its multipolar
couplings to the strong sector are of order $g_*$, is therefore
hypercharge, and it does \emph{not} commute with the whole flavor group.
 The $G$-singlet description applies only to the
undeformed limit, in which the vector is not hypercharge at all.
Throughout this section, the Remedios vector is therefore the hypercharge
boson. An additional Abelian vector commuting with all of $G$, as in
Secs.~\ref{sec:primer}--\ref{sec:CH}, is not a Remedios vector with a
2-group: if it is elementary, its multipoles are of order $e_C$; if it
is composite, the argument of Sec.~\ref{sec:remedios2group} sets its 2-group
class to zero. 

\subsection{Power counting}

Consider a strong sector with a characteristic mass scale $m_*$ and coupling $g_*$, and define $f=m_*/g_*$. According to the Strongly-Interacting Light Higgs (SILH) power counting, the leading-order effective Lagrangian is expressed as \cite{Giudice:2007fh}
\begin{equation}
\mathcal L_{\rm SILH}
=\frac{m_*^4}{g_*^2}\,
\hat{\mathcal L}\!\left[
\frac{\partial_\mu}{m_*},\,
\frac{g_*\Pi}{m_*},\,
\frac{gF_{\mu\nu}}{m_*^2},\,\dots
\right],
\label{eq:SILH}
\end{equation}
where $\Pi$ denotes the Goldstone multiplet. Gauge fields enter through covariant derivatives and field-strength insertions, both weighted by the weak gauge coupling $g$. Here, we relax the {\em minimal coupling} assumption, and all operators can, in principle, be generated at tree level. As a result, there is no loop-factor suppression in the Wilson coefficients.

 The Remedios power counting \cite{Liu:2016idz}, on the contrary, assigns the strong coupling $g_*$ to field-strength insertions while retaining $g$ in the covariant derivatives:
\begin{equation}
\mathcal L_{\rm Rem}
\supset\frac{m_*^4}{g_*^2}\,
\hat{\mathcal L}\!\left[
\frac{\partial_\mu}{m_*},\,
\frac{g_*\Pi}{m_*},\,
\frac{g_*F_{\mu\nu}}{m_*^2},\,\dots
\right].
\label{eq:Rem}
\end{equation}
This separates the strength of multipole interactions from that of minimal gauge interactions. In the construction of Ref.~\cite{Liu:2016idz}, the hierarchy is technically natural: the ratio $g/g_*$ serves as a deformation parameter rather than as a symmetry-breaking spurion.

The difference is manifest in the coefficients of the higher-dimensional operators. For example, dimension-eight operators, schematically denoted by $F^4$, scale as
\begin{equation}
c_{F^4}\sim
\begin{cases}
\displaystyle \frac{g_*^2}{m_*^4},
& \text{Remedios},\\[6pt]
\displaystyle \frac{g^4}{g_*^2m_*^4},
& \text{SILH}.
\end{cases}
\end{equation}
Their contribution to transverse-vector scattering therefore scales as $g_*^2E^4/m_*^4$ in Remedios, compared with $g^4E^4/(g_*^2m_*^4)$ in SILH.

Only the compositeness scale $m_*$ appears in the power
counting~\eqref{eq:Rem}. This is because the effective theory describes
physics below $m_*$, whereas the flavor scale $E_G$ and the one-form scale
$\Lambda_C$ of Eq.~\eqref{eq:scales} lie at or above it, i.e.\ at or above
the cutoff of the effective theory. They are properties of the
ultraviolet completion, not of the effective theory itself, and they leave
only indirect traces below $m_*$: the symmetries $G$ and $U(1)^{[1]}_m$
that the effective theory inherits; symmetry-breaking corrections
suppressed by powers of $m_*/E_G$, or by the decoupling of monopoles at
$\Lambda_C$; and the quantized class $\Theta$, which carries no scale and
enters as a topological term with an integer coefficient. Power counting
below $m_*$ therefore cannot tell whether the ordering~\eqref{eq:scales}
holds, and hence whether a 2-group exists. This is a question about the
ultraviolet, and it is precisely the information that the 2-group and the
emergence-scale inequality supply. For the Remedios vector, we answer it in
Sec.~\ref{sec:remedios2group}.

\subsection{The hypercharge vector and its flavor group}
\label{sec:whichvector}

In the Remedios extension of the MCHM, the hypercharge boson $B_\mu$
gauges the generator $Y=T_{3R}+X$, which lies \emph{inside} $G$.
Hypercharge therefore does not commute with all of $G$, and the 2-group
can only involve the subgroup $G_C\subset G$ that commutes with it. The
2-group, its class $\Theta$, and the constraint of
Sec.~\ref{sec:constraint} all refer to $G_C$. Moreover, the hypercharge
boson is massless only above the electroweak scale, so its Coulomb
window is $v\lesssim E\lesssim m_*$.

\subsection{An Abelian Remedios vector: conditions}
\label{sec:remassump}

Let $a_\mu$ denote the Abelian Remedios vector.  In
the realization of Ref.~\cite{Liu:2016idz}, it is a composite state of the strong dynamics.
Non-Abelian vectors transforming under $G$ lead to a different
structure, which we do not consider. We denote by $e_C$ the gauge
coupling, which multiplies the Maxwell term and sets the coupling of the
photon to unit \emph{charge} ($e_C=g'$ for hypercharge), and by $q$ the charge
of the strong-sector constituents. We consider the following
conditions, labeled (R1)--(R3) to distinguish them from Assumptions~I
and~II:
\begin{itemize}
\item[(R1)] the multipolar couplings of the photon to the strong sector are
of order $g_*$, as in Eq.~\eqref{eq:Rem};
\item[(R2)] \emph{Weak monopole charges.} States below $m_*$ may carry
$U(1)_C$ charge, but their monopole coupling is weak, $e_C\,q\ll g_*$,
so all strong interactions of the photon are multipolar. This is the
condition of Ref.~\cite{Liu:2016idz}, where light resonances carry
charges $q_\Phi\epsilon_C$ in units of $g_*$, with
$\epsilon_C\equiv e_C/g_*\ll1$ [their Eq.~(14), written there for a
generic gauge coupling]. For hypercharge, $e_C=g'$ and $\epsilon_C=\epsilon'$,
and (R2) is automatically satisfied by the SM fermions and the Higgs. In
the strict limit $\epsilon_C\to0$ no light state is charged, and charged
resonances appear only at $m_*$.
Note that $\epsilon_C$ is the coupling of the Remedios vector itself and
is kept non-zero throughout; it should not be confused with the
$G$-breaking spurions, such as the $SU(2)_W$ coupling $g$, which we
switch off when we discuss the exact symmetries of the strong sector.
\item[(R3)] there are no magnetic monopoles below a scale
$\Lambda_C\gtrsim m_*$, so that the magnetic one-form symmetry of
$U(1)_C$ exists below $\Lambda_C$; this is Assumption~II applied to the
Remedios vector.
\end{itemize}
Condition (R1) defines the Remedios regime. The constraints derived below
do not use it: they follow from (R2), (R3) and a non-trivial 2-group class
$\Theta$, together with the ordering of scales discussed in
Sec.~\ref{sec:robust}. We refer to a vector satisfying (R1)--(R3) as a
\emph{Remedios photon}.

It is important to distinguish the two couplings entering (R1). In
Remedios, the charge coupling $e_C=g'$ is weak, while the multipole strength is
of order $g_*$ \cite{Liu:2016idz}. A charge coupling of order $g_*$ is
neither required nor desirable. For an elementary $U(1)_C$, which is
infrared free, $\mathcal O(10)$ charged Dirac fermions above $m_*$ with
$e_Cq\sim2$--$3$ would drive the coupling to a Landau pole within a few
times $m_*$. Conversely, if the photon coupled to the strong sector
\emph{only} through a gauged current, integrating out the heavy charged
states would produce multipolar operators, such as
$F_{\mu\nu}F^{\mu\nu}(\partial\Pi)^2$ and $(F_{\mu\nu}F^{\mu\nu})^2$, with
coefficients controlled by $e_C$, i.e.\ the SILH counting~\eqref{eq:SILH}
with $g\to e_C$. Nor can an elementary vector acquire Remedios-strength
multipoles through a controllable mixing with the strong sector: as shown
in Ref.~\cite{Liu:2016idz}, the required coupling
$\epsilon_FF_{\mu\nu}\mathcal O^{\mu\nu}$ to a conformal strong sector is
always irrelevant, since unitarity forces $\dim\mathcal O_{\mu\nu}\geq2$,
with equality only for a free field. Remedios-strength multipoles
therefore require the vector to be part of the strong dynamics itself.

\subsection{Does a Remedios vector carry a 2-group?}
\label{sec:remedios2group}

A 2-group exists only if the ordering~\eqref{eq:scales} holds: the
magnetic one-form symmetry of the vector must exist up to a scale
$\Lambda_C$ at least as high as the scale $E_G$ at which the relevant
flavor directions become good symmetries. As discussed in
Sec.~\ref{sec:remedios}, this cannot be decided within the effective
theory below $m_*$; it depends on what kind of object the vector is in the
ultraviolet. The relevant flavor directions are those of $G_C$, i.e.\
those that commute with the vector, along which $\Theta\neq0$; the
argument applies equally to any Abelian vector with Remedios-strength
multipoles. The two natural possibilities
for the vector pull in opposite directions.

\emph{An elementary vector.} If $U(1)_C$ is an elementary gauge field with
weak $e_C$, its magnetic one-form symmetry exists up to the scale of its
UV completion, which can lie far above $m_*$. The ordering holds and the
2-group is present. However, it is then unclear how the vector acquires
Remedios-strength multipoles. In the standard mechanism, the elementary
vector mixes with a strong-sector vector; the massless combination has
$e_C^{-2}=g_{\rm el}^{-2}+g_*^{-2}$ and its multipoles are therefore of order $e_C$, not
$g_*$. As recalled in Sec.~\ref{sec:remassump}, a direct mixing
$\epsilon_FF_{\mu\nu}\mathcal O^{\mu\nu}$ with a conformal strong sector
is always irrelevant \cite{Liu:2016idz}.

\emph{A strong-sector vector.} If the vector is part of the strong sector,
as in the technically natural realization of Ref.~\cite{Liu:2016idz},
Remedios-strength multipoles arise naturally. However, the vector, and
with it its magnetic one-form symmetry, then exists only below the
compositeness scale, $\Lambda_C\sim m_*$. The ordering~\eqref{eq:scales}
then leaves two possibilities, neither of which supports a useful 2-group
in a composite Higgs model.
\begin{itemize}
\item \emph{The flavor directions are symmetries of the UV theory,
$E_G\gg m_*$.} This is the situation of a fundamental composite Higgs
model, where they are hyperfermion flavor symmetries, and it is what the
composite Higgs mechanism requires: the Higgs is light because it is a
pNGB of a symmetry that is broken explicitly only by small spurions at
$m_*$. The ordering then fails, and by the emergence inequality of
Sec.~\ref{sec:robust} $\Theta$ must vanish.
\item \emph{The flavor directions with $\Theta\neq0$ emerge only at the
compositeness scale, $E_G\sim m_*$.} They are then broken explicitly by
unsuppressed effects at $m_*$. In all the cases studied in this paper,
these directions lie in the symmetry that protects the Higgs: the axial
generators of QCD-like cosets (Sec.~\ref{sec:CH}), and $SO(5)$ for the
Remedios vector (Sec.~\ref{sec:MCHM}). Breaking them at order one at $m_*$ removes the
symmetry protection of the Higgs, and with it the solution of the
hierarchy problem. Moreover, the 2-group window
$m_*\lesssim E\lesssim E_G$ closes, so even a non-zero class would have no
robust infrared consequences.
\end{itemize}
The only remaining escape is a class supported on flavor directions
outside the symmetry that protects the Higgs, which requires an enlarged
flavor group.

\emph{A direct argument.} The first case does not rest on the parametric
emergence inequality alone; it follows from the Ward identities of
$G_C$. Suppose that $G_C$ is an exact symmetry of the ultraviolet theory,
once the spurions are switched off, and that below $m_*$ a massless
emergent vector $a_\mu^C$ couples to a current $J_C$ with
$\Theta|_{G_C}\neq0$. In the infrared, Eq.~\eqref{eq:problem} then gives
an \emph{operator-valued} divergence,
$\partial_\mu J^\mu_G\supset(\kappa/8\pi^2)\,\epsilon^{\mu\nu\rho\sigma}
f^C_{\mu\nu}\partial_\rho A^G_\sigma$, which the 2-group absorbs only by
a shift of the background $B$ of the magnetic one-form symmetry. If the
ultraviolet theory has no such magnetic symmetry, as for a vector that is part of
the strong dynamics, there is no $B$ to shift. Its $G_C$ Ward identities,
in the presence of background fields, then contain the c-number 't~Hooft
anomaly and, at most, contact terms of the form $\lambda\,dX\wedge F_G$
with $X$ a local gauge-invariant operator, which are scheme dependent and
can be removed by local counterterms. The infrared variation is of
neither kind: because $a_\mu$ is massless, it produces long-range,
non-local correlations between $\partial_\mu J^\mu_G$ and the photon
field, and it cannot be written as $dX\wedge F_G$ with $X$ gauge
invariant. Since Ward identities are exact and hold at all scales, the
infrared term must vanish, i.e.\ $\Theta|_{G_C}=0$. The only way to avoid this conclusion would be a local counterterm that
cancels the operator-valued variation, and it is instructive to see why
none exists for a massless vector. The candidate is fixed by the form of
the variation. Since $\delta_G\,\mathrm{CS}(A^G)=d\,\tr(\lambda^G\,dA^G)$,
the counterterm $-W_{\rm CS}$, with
\begin{equation}
W_{\rm CS}=\frac{i\kappa}{8\pi^2}\int a^C\wedge\mathrm{CS}(A^G),
\end{equation}
as in Appendix~\ref{app:GW}, has a flavor variation that cancels the
operator-valued term, so that the flavor Ward identity would again
contain only c-numbers. Up to terms that are separately invariant under
both $G$ and $U(1)_C$, this is the unique local functional with this
property: it is the Bardeen counterterm that moves the mixed anomaly
between the two factors. The price is $U(1)_C$ gauge invariance. Under
$a\to a+d\alpha$,
\begin{equation}
\delta_\alpha W_{\rm CS}=-i\kappa\int\alpha\,c_2(F_G)\neq0 ,
\end{equation}
so adding $-W_{\rm CS}$ simply transfers the anomaly from the flavor
currents back to the $U(1)_C$ current. For a dynamical gauge field this
is not an option, since a gauge anomaly makes the theory inconsistent.
The mixed anomaly can therefore sit only in the flavor Ward identity,
where it is operator-valued, and this is incompatible with an exact
$G_C$ unless $\Theta|_{G_C}=0$.

The situation is different in a Higgs phase. If the vector is massive,
the infrared contains a St\"uckelberg field $\sigma$, the would-be
Goldstone boson that it eats, which shifts as $\sigma\to\sigma+\alpha$
under $a\to a+d\alpha$. The combination $a-d\sigma$ is then gauge
invariant, and the counterterm
\begin{equation}
-\frac{i\kappa}{8\pi^2}\int(a-d\sigma)\wedge\mathrm{CS}(A^G)
\end{equation}
cancels the operator-valued flavor variation while preserving $U(1)_C$
gauge invariance. Integrating the $d\sigma$ term by parts gives an
axion-like coupling $\propto\kappa\,\sigma\,c_2(F_G)$. This coupling
reproduces the c-number 't~Hooft anomaly of the ultraviolet theory,
exactly as in the weak-coupling discussion of Sec.~\ref{sec:constraint},
where breaking $U(1)_C$ matches the anomaly without constraining $G$.
A massive composite vector can therefore couple to a current with a
non-zero mixed anomaly; a massless one cannot.

The $\omega$ meson of QCD illustrates this distinction. It couples to the
baryon current, which has the mixed anomaly $\kappa_L=-\kappa_R=1$ with
the exact $SU(N_f)_L\times SU(N_f)_R$ chiral symmetry. In the
hidden-local-symmetry description, the $\omega$ is the gauge field of a
hidden $U(1)$ that is Higgsed by compensator fields, and the effective
Lagrangian contains the anomalous $\omega\cdot J_{\rm GW}$ coupling
responsible for $\omega\to3\pi$ \cite{Fujiwara:1984mp}. The compensator
fields play the role of $\sigma$, and the Chern--Simons terms of the
hidden-local-symmetry Lagrangian are written in terms of gauge-invariant
combinations of this type. This is consistent with exact chiral symmetry
precisely because the $\omega$ is massive. A \emph{massless} composite
$\omega$ with the same coupling would leave an operator-valued anomaly
in the chiral Ward identities, which exact chiral symmetry forbids. An elementary
gauged baryon number, by contrast, whose magnetic one-form symmetry exists in the
ultraviolet, is consistent with it and carries a genuine 2-group
(Sec.~\ref{sec:primer}).  The argument does not cover a composite vector that inherits a magnetic
one-form symmetry from the ultraviolet. Such a vector necessarily
overlaps with an elementary gauge field: if the ultraviolet theory is a
CFT, a conserved two-form current has dimension two, which saturates the
unitarity bound and forces it to be the field strength of a free Maxwell
field. An inherited magnetic symmetry therefore means mixing with an
elementary $U(1)$, which is the elementary case above, with multipoles
of order $e_C$. The Ward-identity argument itself does not assume
renormalization group flows with CFT endpoints, and it applies to
non-Abelian $G_C$ directly.

In short, the 2-group needs the vector to behave like an elementary field,
while Remedios-strength multipoles need it to behave like a composite one.
A natural Remedios vector therefore carries no
non-trivial 2-group with a flavor symmetry of the UV theory. The
statement holds up to corrections controlled by the spurions that break
$G_C$ explicitly. It assumes that the ultraviolet theory is a quantum
field theory in which $G_C$ is generated by local conserved currents;
Ref.~\cite{Liu:2016idz} suggests that Remedios may admit no UV completion
within ordinary quantum field theory, in which case the argument need
not apply. Conversely, a
measured non-trivial 2-group, for instance through the quantized vertex of
Eq.~\eqref{eq:aJ}, would argue against Remedios-type compositeness of the
vector.

In the remainder of this section we apply this result to the Remedios
extension of the MCHM, where it becomes a selection rule on the
ultraviolet constituents. If the hypercharge boson were instead
elementary-like, a non-zero class would be a genuine 2-group and the
constraint of Sec.~\ref{sec:constraint} would apply to $G_C$; such a
boson, however, has multipoles of order $g'$ and is not a Remedios
vector.

\subsection{Remedios with a composite Higgs}
\label{sec:MCHM}

We now apply these results to the Remedios extension of the MCHM. For
vanishing spurions, the strong sector of Ref.~\cite{Liu:2016idz} has the
symmetry
$[SO(5)\times\widetilde{SU}(2)\times U(1)_X]_{\rm global}\times
[U(1)^4]_{\rm local}$, with the three gauge bosons $W^a_\mu$ transforming as a triplet
of $\widetilde{SU}(2)$ and the hyper-photon $B_\mu$ a singlet in this
undeformed limit. The non-simple flavor
group is not an extra assumption. If the strong multipolar couplings of
$W^a_\mu$ are to preserve $SO(5)$, which protects the Higgs potential,
$W^a_\mu$ must be a triplet of some group; $SO(5)$ has no
three-dimensional irrep (its smallest are $\mathbf1,\mathbf4,\mathbf5,
\mathbf{10}$), so this must be an additional
$\widetilde{SU}(2)\not\subset SO(5)$. When the gauge couplings are switched
on, $SU(2)_W$ gauges the diagonal subgroup $SU(2)_D$ of
$SU(2)_L\subset SO(4)\cong SU(2)_L\times SU(2)_R\subset SO(5)$ and $\widetilde{SU}(2)$, and the hyper $U(1)_Y$
gauges $T_{3R}+X$, where $T_{3R}$ is the Cartan generator of $SU(2)_R$. As in Sec.~\ref{sec:nonsimple}, $SU(2)_L$ and $SU(2)_R$ have embedding
index one in $SO(5)$, Eq.~\eqref{eq:SO5restriction}, so any $U(1)$ with a
mixed anomaly with $SO(5)$ contributes equally to $SU(2)_L$ and
$SU(2)_R$. This fact drives the analysis below.

Here $U(1)_C=U(1)_Y$. We first identify the flavor symmetry that enters
the 2-group, then list the triangle diagrams that define the 2-group class, then
use gauge-anomaly cancellation to relate them, and finally ask which
vacua are allowed.

\emph{Step 1: the flavor group $G_C$.}
Gauging $Y=T_{3R}+X$ couples $a_\mu^C$ to the current $J^\mu_Y$. A flavor
generator $T$ remains a symmetry of the gauged theory only if it leaves
this coupling invariant, i.e.\ only if $[T,Y]=0$. Generators with
$[T,Y]\neq0$ rotate $J_Y$ into other currents. They are explicitly broken
by the gauging, at order $e_C$, and are not part of the global symmetry
on which the 2-group is built.\footnote{They remain approximate
symmetries, and their breaking by $e_C$ contributes to the pNGB
potential. The 2-group, however, concerns the exact symmetries of the
gauged theory.} The relevant flavor group is therefore the commutant
of $Y$ in $G$.

We work in the limit $g\to0$. $SU(2)_L$ is then a global symmetry
rather than a gauge symmetry, and it can enter the 2-group. For $g\neq0$
its mixed anomaly with $Y$ would instead be a gauge anomaly, which must
vanish.

Since $U(1)_X$ commutes with all of $SO(5)$, $[T,Y]=[T,T_{3R}]$ for
$T\in SO(5)$, and we need the generators of $SO(5)$ that commute with
$T_{3R}$. A generator commutes with $T_{3R}$ if and only if it carries
zero $T_{3R}$ charge under the adjoint action. Under
$SO(4)\simeq SU(2)_L\times SU(2)_R$ the adjoint of $SO(5)$ decomposes
as
\begin{equation}
\mathbf{10}=(\mathbf3,\mathbf1)\oplus(\mathbf1,\mathbf3)\oplus
(\mathbf2,\mathbf2),
\end{equation}
with $T_{3R}$ charges:
\begin{itemize}
\item $(\mathbf3,\mathbf1)$: charge $0$ for all three generators, so
all of $SU(2)_L$ commutes with $T_{3R}$;
\item $(\mathbf1,\mathbf3)$: charges $+1,0,-1$, so only $T_{3R}$ itself
commutes; the raising and lowering combinations
$T^\pm_R=T^1_R\pm iT^2_R$ do not;
\item $(\mathbf2,\mathbf2)$: charges $\pm\tfrac12$, so none of the four
coset generators commute.  These charges are the
hypercharges $\pm\tfrac12$ of the Higgs doublet components, as they must be, since the Higgs is the
Goldstone field along these directions.
\end{itemize}
The commutant of $T_{3R}$ in $SO(5)$ is therefore $SU(2)_L\times U(1)_R$,
where $U(1)_R$ is generated by $T_{3R}$. The same result follows in the spinor,
$\mathbf4=(\mathbf2,\mathbf1)\oplus(\mathbf1,\mathbf2)$, on which
$T_{3R}={\rm diag}(0,0,\tfrac12,-\tfrac12)$: the commuting $4\times4$
matrices are block diagonal on its eigenspaces, and intersecting them
with the generators of $SO(5)\simeq Sp(4)$ leaves only $SU(2)_L$ and
$T_{3R}$.

Adding $\widetilde{SU}(2)$ and $U(1)_X$, which commute with all of
$SO(5)$ and hence with $Y$, gives
\begin{equation}
G_C=SU(2)_L\times U(1)_R\times\widetilde{SU}(2)\times U(1)_X .
\end{equation}

\emph{Step 2: the triangle coefficients.} Following
Sec.~\ref{sec:criterion}, the class is determined by the triangle
diagrams with one hypercharge current and two currents of $G_C$. Consider
a strong-sector Weyl fermion in a representation $R$ of $SO(5)$, $r$ of
$\widetilde{SU}(2)$, with $X$ charge $x$. Under
$SU(2)_L\times SU(2)_R$, $R$ decomposes into blocks $(a,b)$. Summing
$Y=T_{3R}+x$ over the states of a block, the $T_{3R}$ part drops out
whenever it appears linearly, because $T_{3R}$ is traceless on every
$SU(2)_R$ multiplet. Only the $X$ charge survives in the following three
types of triangles:
\begin{itemize}
\item $Y$--$SU(2)_L$--$SU(2)_L$: the coefficient is
$\sum x\,\dim r\;T_L(R)$. Since $SU(2)_L$ has embedding index one in
$SO(5)$, $T_L(R)=\mathrm{ind}_{SO(5)}(R)$, and the coefficient is
\begin{equation}
\kappa^X\equiv\sum_{\rm strong}x\,\dim r\;\mathrm{ind}_{SO(5)}(R).
\label{eq:kappaX}
\end{equation}
\item $Y$--$\widetilde{SU}(2)$--$\widetilde{SU}(2)$: the coefficient is
$\kappa^X_{\widetilde{SU}(2)}\equiv\sum x\,\dim R\;T(r)$.
\item $Y$ with two Abelian currents: for the generator $aT_{3R}+bX$ of
$U(1)_R\times U(1)_X$,
\begin{eqnarray}\nonumber
\mathcal A(aT_{3R}+bX)&=&\sum Y\,(aT_{3R}+bX)^2\\
&=&(a^2+2ab)\,\kappa^X+b^2\sum x^3 ,
\label{eq:Yabelian}
\end{eqnarray}
where we used $\sum T_{3R}^3=0$, $\sum T_{3R}x^2=0$, and
$\sum x\,T_{3R}^2=\kappa^X$, the last because $SU(2)_R$, like
$SU(2)_L$, has embedding index one in $SO(5)$.
\end{itemize}
Mixed triangles with one non-Abelian and one Abelian current vanish,
because the non-Abelian generators are traceless.

\emph{Step 3: gauge-anomaly cancellation.} Because $SU(2)_W$ and
$U(1)_Y$ are gauged, some of these triangles are gauge anomalies. The SM
fermions cancel their gauge anomalies by themselves, so if they are
elementary, the strong sector must do so as well. Since
$SU(2)_W={\rm diag}(SU(2)_L,\widetilde{SU}(2))$, the $Y$--$SU(2)_W^2$
anomaly is the sum of the first two coefficients, and the $Y^3$ anomaly
is $\sum Y^3=3\kappa^X+\sum x^3$. Their cancellation gives
\begin{equation}
\kappa^X_{\widetilde{SU}(2)}=-\kappa^X,\qquad \sum x^3=-3\kappa^X .
\end{equation}
Inserting the second relation in Eq.~\eqref{eq:Yabelian} gives
$\mathcal A(aT_{3R}+bX)=\kappa^X(a+3b)(a-b)$. Every triangle coefficient
is therefore proportional to the single number $\kappa^X$: the class is
non-trivial if and only if $\kappa^X\neq0$.

\emph{Step 4: which vacua are allowed.} By the constraint of
Sec.~\ref{sec:constraint}, a massless hypercharge boson in the window
$v\lesssim E\lesssim m_*$ requires every unbroken generator of $G_C$
to have vanishing triangle coefficients. The Goldstone bosons cannot help along
unbroken directions (Sec.~\ref{sec:pheno}). The coefficients vanish on
$SU(2)_D={\rm diag}(SU(2)_L,\widetilde{SU}(2))$, since
$\kappa^X+\kappa^X_{\widetilde{SU}(2)}=0$, and on hypercharge itself,
$a=b$; both statements are guaranteed by rule (i) of
Sec.~\ref{sec:criterion}, since these directions are gauged. They do not
vanish on $SU(2)_L$ or $\widetilde{SU}(2)$ separately, nor on
$U(1)_R\times U(1)_X$ as a whole. The MCHM vacuum, $H=SO(4)\times\widetilde{SU}(2)\times U(1)_X$, contains
every generator of $G_C$: $SU(2)_L$ and $T_{3R}$ lie in $SO(4)$, and
$\widetilde{SU}(2)$ and $U(1)_X$ are unbroken. The class, which lives on
$G_C$, therefore has no component along any broken direction. Goldstone
bosons can carry the class only along spontaneously broken generators,
since the Goldstone--Wilczek current is built from them, as for the
axial pions of QCD with gauged baryon number. The only generators broken
by the MCHM vacuum are the four Higgs directions, and these do not belong
to $G_C$: they carry hypercharge $y_T=\pm\tfrac12$ and do not commute with
$Y$. Hence the Higgs doublet, the only Goldstone multiplet of the MCHM
coset, cannot carry the class, and the non-zero coefficients along
$SU(2)_L$, $\widetilde{SU}(2)$ and $U(1)_R\times U(1)_X$ are left
unmatched unless $\kappa^X=0$. The MCHM vacuum is
therefore consistent if and only if $\kappa^X=0$. For a composite
hypercharge vector this is not a restriction on the vacuum but on the
ultraviolet constituents: as explained below, a non-zero $\kappa^X$ is
incompatible with compositeness of the vector whatever the infrared
spectrum, so the question of how a non-zero $\kappa^X$ would be matched
does not arise. Note that $\kappa^X$ need not be an integer: its
normalization depends on that of $X$.

\emph{Meaning of $\kappa^X$ for a composite vector.} One might worry
that the anomaly coefficients defining the class cannot be computed from
the strong-sector constituents if the hypercharge boson is composite and
does not exist above $m_*$. These coefficients, however, do not require
the gauge field, only the current to which it couples. Since $Y$ is a
generator of $G$, $\kappa^X$ is part of the ordinary 't~Hooft anomaly of
the global flavor symmetry, $\tr(T_Y\{T_a,T_b\})$ summed over the
constituents, and it is well defined in the ultraviolet whether or not
hypercharge is gauged there. What depends on the nature of the vector is
its interpretation. If the hypercharge boson is elementary, existing
above $E_G$, $\kappa^X$ is a genuine 2-group class, constrained as in
Step~4; such a boson, however, has multipoles of order $g'$ and is not a
Remedios vector. If it is composite, the ultraviolet contains only the global
symmetry with this 't~Hooft anomaly, and the infrared contains an
emergent photon coupled to the corresponding current. 

Notice that the additional $\widetilde{SU}(2)$ is what makes a non-zero $\kappa^X$
consistent with gauge invariance. In a standard MCHM with
$G=SO(5)\times U(1)_X$ and elementary SM fermions, $SU(2)_W=SU(2)_L$, and
the strong-sector contribution to the $Y$--$SU(2)_W^2$ gauge anomaly is
exactly $\kappa^X$, which must therefore vanish for any hypercharge
vector. With $\widetilde{SU}(2)$, gauge invariance only requires
$\kappa^X_{\widetilde{SU}(2)}=-\kappa^X$, and it is compositeness of the
Remedios vector, through the emergence argument, that forces
$\kappa^X=0$. In the Remedios extension of the MCHM, the condition
$\kappa^X=0$ is therefore a genuine consequence of the 2-group rather
than of gauge-anomaly cancellation.

\emph{Comparison with ordinary composite Higgs models.} In ordinary
composite Higgs models, with elementary transverse vectors and no
$\widetilde{SU}(2)$, $\kappa^X=0$ holds automatically: $SU(2)_W$ lies
inside $SO(5)$, and electroweak gauge-anomaly cancellation forces it. In
their fermionic completions (for example, $SU(5)/SO(5)$, $SU(4)/Sp(4)\cong 
SO(6)/SO(5)$) this is visible directly, since the
electroweak hyperfermions carry $Y=T_{3R}$ and no $X$ charge
\cite{Ferretti:2013kya,Ma:2015gra}. These completions do not describe
Remedios, which requires the additional $\widetilde{SU}(2)$ and for which
no ultraviolet completion is known. For Remedios, $\kappa^X$ is therefore
not fixed by any known construction. Instead, the argument above
\emph{requires} $\kappa^X=0$ for a composite hypercharge vector: any
ultraviolet completion of Remedios must assign $X$ charges to its
electroweak constituents such that their $SO(5)$-weighted sum vanishes.

\emph{When does $\kappa^X$ vanish?} Whether $\kappa^X=0$ holds depends on
how $U(1)_X$ acts on the $SO(5)$-charged constituents. As for any $U(1)$
commuting with a simple group (Sec.~\ref{sec:simpleG}), $U(1)_X$ acts
with a single charge on each irreducible multiplet, and $\kappa^X$ is the
index-weighted sum of these charges. It vanishes if $U(1)_X$ acts only on
$SO(5)$ singlets, or if the $SO(5)$-charged constituents are vectorlike
under $U(1)_X$: a Dirac constituent consists of two Weyl fermions in
different multiplets, $(R,r)_x$ and $(\bar R,\bar r)_{-x}$, whose
contributions cancel because the representations of $SO(5)$ and
$\widetilde{SU}(2)$ are real or pseudoreal. In that case $SO(5)$ acts as a
vector subgroup of a larger chiral symmetry, and the cancellation is the
analog of the vanishing of the class on $SU(N_f)_V$ in QCD-like cosets.
By contrast, if the electroweak constituents form a single irreducible
multiplet, as in hypercolor theories with real or pseudoreal
representations, a $U(1)_X$ acting on them has a common charge and
$\kappa^X\neq0$ unavoidably, as for the $U(1)$'s of
Sec.~\ref{sec:simpleG}. In such theories, however, the diquark
condensate carries charge $2x$ under a common $U(1)_X$. Since the
reference vacuum preserves $SO(4)\ni T_{3R}$, the condensate is neutral
under $T_{3R}$, so its hypercharge is $2x$, and a non-zero $x$ would break
hypercharge at $m_*$. Hence $X=0$ on the electroweak constituents, and
$\kappa^X=0$, is forced. In theories with complex representations, the
constituents $\psi$ and $\tilde\psi$ form distinct multiplets, and any
$X$ assignment that leaves the condensate $\tilde\psi\psi$ neutral is
vectorlike, so that again $\kappa^X=0$. A non-zero $\kappa^X$ therefore
requires an assignment of $X$ charges that is chiral with respect to
$SO(5)$, and the selection rule $\kappa^X=0$ favors completions in which
the $SO(5)$-charged constituents are either $X$-neutral or vectorlike
under $U(1)_X$. Since no fermionic completion of the Remedios flavor
group is known, these statements characterize the ultraviolet structures
compatible with a composite hypercharge vector rather than an existing
model.

\section{Conclusions}
\label{sec:conclusions}

A massless Abelian gauge field coupled to a strong sector is constrained
by a 2-group whenever it has mixed anomalies with the flavor symmetry.
The practical lessons are:
\begin{itemize}
\item A massless $U(1)_C$ photon and an unbroken chiral symmetry with
$\Theta|_H\neq0$ cannot coexist in a sector whose only gapless field is
the photon. The photon requires either symmetry breaking to a good
subgroup or light $U(1)_C$-charged fermions.
\item Good subgroups are those on which every triangle coefficient
$\mathcal A(T)$ with one $U(1)_C$ current vanishes. Gauged subgroups are
automatically good, simple factors carry a single sign, and counting the
directions of each sign bounds the size of the unbroken group.
\item For fundamental composite Higgs completions, simple-$G$ cosets admit
no 2-group with the same $G$ once electroweak gauging is consistent.
A partially non-simple group, such as the flavor group
$SO(5)\times\widetilde{SU}(2)\times U(1)_X$ of the Remedios extension of
the MCHM, allows a class but forces spontaneous custodial breaking.
QCD-like cosets with gauged hyperbaryon number are the natural home of a
non-trivial 2-group, and in that case it restricts the vacuum to
patterns on which $\Theta$ vanishes, such as the composite-Higgs vacuum.
\item The IR consequences are quantized: stable $U(1)_C$-charged
hyperbaryons and anomalous couplings of the photon, an
$\omega\pi^0\gamma$-like pNGB--photon--electroweak-boson vertex and an
$\omega\to3\pi$-like photon--three-pNGB vertex. With
the standard electroweak embedding and odd $N_{\rm HC}$, the hyperbaryons
carry half-integer electric charge \cite{Ma:2015gra}; gauging makes them
exactly stable and their relic symmetric, which requires
$T_{\rm RH}\lesssim m_{\mathcal B}/50$ or a modified embedding. The
anomalous vertex is normalized by the charge coupling, so measuring it
would fix the integer $\kappa$. It predicts decays of the
electroweak-triplet pNGBs into $\gamma$, $Z$ or $W$ plus missing energy,
and keeps the massless $U(1)_C$ photon in equilibrium down to
$T\sim3$--$45$~GeV, giving $\Delta N_{\rm eff}\simeq0.07$ if the
reheating temperature lies above that.
\item The 2-group class is quantized, so these statements hold for any
value of the $U(1)_C$ charge coupling. They require only that the
magnetic one-form symmetry emerge above the flavor scale, as it does for
a photon that is a gauge field of the UV theory.
\item A natural Remedios vector, composite at the compositeness scale,
carries no non-trivial 2-group with an exact flavor symmetry of the UV
theory; this follows directly from the Ward identities of that symmetry.
In the Remedios extension of the MCHM, where the vector is hypercharge,
this is a selection rule: the $SO(5)$-weighted sum $\kappa^X$ of the
$U(1)_X$ charges of the strong-sector constituents must vanish.
\end{itemize}
Natural next steps are the extension of the analysis to the colored
sector of completions with top partners, the dynamics of vacuum
alignment in the presence of the 2-group, the
construction of ultraviolet completions of the Remedios flavor group
that satisfy $\kappa^X=0$, and the fate of the 2-group across the
finite-temperature composite phase transition.

\begin{acknowledgments}
We would like to thank Seth Koren for valuable comments on the manuscript. We acknowledge the use of Claude Opus 5.5 by Anthropic to help with drafting and computations. All computations and arguments are checked by the authors, who take full responsibility for the correctness of the results.
M.A. is grateful to Nankai University for hospitality where this project was initiated, and to the University of Toronto, where a part of the project was completed. M.A. is supported by the STFC consolidated grant UKRI4226. The work of NC is partially supported by the National Natural Science Foundation of China (under Grant No. 12275140) and Nankai University. The work of DL was partially supported by the National Natural
Science Foundation of China under Grants No. 12321005 and partially supported by the Shandong Provincial Department of Science and Technology under Project No. TQ012025001.
\end{acknowledgments}

\appendix
\section{From the anomaly polynomial to the 2-group}
\label{app:derivation}

We use QCD-like hypercolor with gauged hyperbaryon number to illustrate
the derivation. Lower-case letters denote dynamical fields and upper-case
letters denote backgrounds, and we work in Euclidean signature, with
anomalous variations $\delta\log Z=i\int I_4^{(1)}$ obtained by descent
from the anomaly polynomial $I_6=\Omega_6$. We use Hermitian gauge fields throughout, $A=A^aT^a$ with
$\tr_{\rm F} T^aT^b=\tfrac12\delta^{ab}$, so that $F=dA-iA\wedge A$, the
infinitesimal gauge transformations are $\delta_CA^C=d\lambda^C$ and
$\delta_LA^L=d\lambda^L-i[A^L,\lambda^L]$, and the Chern--Simons form
$\mathrm{CS}(A)=\tr\bigl(A\,dA-\tfrac{2i}{3}A^3\bigr)$ satisfies
$d\,\mathrm{CS}(A)=\tr F\wedge F$ and
$\delta\,\mathrm{CS}(A)=d\,\tr(\lambda\,dA)$.

 The six-form anomaly polynomial contains the
mixed terms
\begin{equation}
(2\pi)^2\Omega_6\supset\frac{\kappa_L}{2}F^C\wedge\tr F^L\wedge F^L
+\frac{\kappa_R}{2}F^C\wedge\tr F^R\wedge F^R,
\end{equation}
with $\kappa_L=-\kappa_R=\kappa$. Each term is a product of closed forms
and can be written as $d$ of a five-form in two inequivalent ways, which
differ by the four-dimensional counterterms $r_{L,R}$:
\begin{equation}
\begin{split}
\frac{\kappa}{2}F^C\wedge\tr F^L\wedge F^L\to{}&
\frac{\kappa}{2}A^C\wedge\tr F^L\wedge F^L\\
&+r_L\,d\bigl[A^C\wedge\mathrm{CS}(A^L)\bigr].
\end{split}
\end{equation}

The resulting variations of the partition function are
\begin{align}
\delta_C\log Z&=\frac{i}{4\pi^2}\int\lambda^C\Bigl[
\bigl(\tfrac{\kappa}{2}-r_L\bigr)\tr F^L\wedge F^L\nonumber\\
&\qquad\qquad-\bigl(\tfrac{\kappa}{2}+r_R\bigr)\tr F^R\wedge F^R\Bigr],\\
\delta_L\log Z&\supset\frac{i\,r_L}{4\pi^2}\int\tr\bigl[\lambda^L
F^C\wedge dA^L\bigr],
\end{align}
and similarly for $R$. Gauging $U(1)_C$ requires $\delta_C\log Z=0$, which
fixes $r_L=-r_R=\kappa/2$. The flavor variation then contains the
\emph{dynamical} field strength,
\begin{equation}
\delta_L\log Z\supset\frac{i\kappa}{8\pi^2}\int\tr\bigl[\lambda^L
f^C\wedge dA^L\bigr],
\end{equation}
which is not a c-number. Adding $\frac{i}{2\pi}\int B\wedge f^C$ and
transforming
\begin{equation}
B\to B+d\Lambda-\frac{\kappa}{4\pi}\tr\bigl[\lambda^L dA^L-\lambda^R
dA^R\bigr]
\end{equation}
cancels this term. This is Eq.~\eqref{eq:Bshift} with
$\Theta=\kappa[c_2(F_L)-c_2(F_R)]$. On the diagonal,
$\lambda^L=\lambda^R$ and $A^L=A^R$, the shift vanishes, so $SU(N_f)_V$ is a
good subgroup.

\section{How the Goldstone bosons carry the 2-group}
\label{app:GW}

In this appendix we show that the coupling~\eqref{eq:aJ} is not an
additional input: once $G$ is spontaneously broken, it is the unique
$U(1)_C$-invariant way for the infrared theory to realize the 2-group. We
use the conventions of Appendix~\ref{app:derivation}, with QCD-like
hypercolor, flavor backgrounds $A^{L,R}$, the Goldstone matrix
$U\in SU(N_f)$, and the dynamical $U(1)_C$ gauge field $a$ normalized so
that charges are integers, $f^C=da$. For a canonically normalized field
$a\to e_Ca$.

\emph{What the infrared must reproduce.} Below $m_*$ the hyperfermions
are gapped, and the infrared effective action $W_{\rm IR}[a,U;A^L,A^R,B]$
must reproduce two properties of the ultraviolet theory derived in
Appendix~\ref{app:derivation}: (i) $U(1)_C$ gauge invariance,
$\delta_CW_{\rm IR}=0$; and (ii) the operator-valued flavor variation
\begin{equation}
\delta_LW_{\rm IR}\supset\frac{i\kappa}{8\pi^2}\int\tr\bigl[\lambda^L
f^C\wedge dA^L\bigr],
\label{eq:IRvar}
\end{equation}
and similarly for $R$ with $\kappa\to-\kappa$, which is canceled by the
shift of $B$.

\emph{The photon alone cannot do it.} The only local functional of $a$
and the backgrounds with the variation~\eqref{eq:IRvar} is the
counterterm of Appendix~\ref{app:derivation},
\begin{eqnarray}\nonumber
W_{\rm CS}&=&\frac{i\kappa}{8\pi^2}\int a\wedge\bigl[\mathrm{CS}(A^L)
-\mathrm{CS}(A^R)\bigr]\,, \\
d\,\mathrm{CS}(A)&=&\tr F\wedge F .
\end{eqnarray}
Since $\delta_L\mathrm{CS}(A^L)=d\,\tr(\lambda^LdA^L)$, it has the right
flavor variation. But it is not $U(1)_C$ invariant: under
$a\to a+d\alpha$,
\begin{equation}
\delta_CW_{\rm CS}=-i\kappa\int\alpha\,\bigl[c_2(F_L)-c_2(F_R)\bigr]\neq0 .
\end{equation}
In the ultraviolet, this variation is canceled by the hyperfermion
triangle. In a phase whose only light field is the photon, nothing
cancels it, and $U(1)_C$ would be anomalous. This is the origin of the
statement that a massless photon with an unbroken chiral group and a
gapped spectrum is inconsistent.

\emph{The Goldstone bosons do it.} In the broken phase the infrared
contains the gauged Goldstone--Wilczek current $J_{\rm GW}[U,A^L,A^R]$
\cite{Goldstone:1981kk,Witten:1983tw}. It is invariant under flavor
transformations, normalized to unit charge for a Skyrmion, and its
divergence in the presence of backgrounds reproduces the mixed anomaly of
the hyperfermions,
\begin{equation}
d\star J_{\rm GW}=c_2(F_L)-c_2(F_R).
\end{equation}
The combination
\begin{eqnarray}\nonumber
W_{\rm GW}&=&i\kappa\int a\wedge\mathcal J,\\
\mathcal J&\equiv&\frac{1}{8\pi^2}\bigl[\mathrm{CS}(A^L)-\mathrm{CS}(A^R)
\bigr]-\star J_{\rm GW},
\label{eq:WGW}
\end{eqnarray}
then satisfies both requirements. The three-form $\mathcal J$ is closed,
$d\mathcal J=0$, so $W_{\rm GW}$ is invariant under $a\to a+d\alpha$.
Because $J_{\rm GW}$ is flavor invariant, the flavor variation comes
entirely from the Chern--Simons terms and is exactly
Eq.~\eqref{eq:IRvar}. With $B$ coupled as in Sec.~\ref{sec:primer},
$W_{\rm GW}$ therefore realizes the 2-group in the infrared. Its
$J_{\rm GW}$ part is the coupling~\eqref{eq:aJ}.

\emph{The coefficient is fixed.} Any other infrared term with the same
$U(1)_C$ and flavor variations differs from $W_{\rm GW}$ by a functional
that is invariant under both. Such functionals are ordinary local
interactions, e.g.\ the multipolar operators
$F^C_{\mu\nu}F^{C\,\mu\nu}(\partial\Pi)^2$, and cannot shift the
coefficient of the topological term. The coefficient of
$a\cdot J_{\rm GW}$ is therefore the ultraviolet anomaly $\kappa$, for any
value of $e_C$ and any strength of the multipolar couplings. Since
$\int\star J_{\rm GW}$ over space is the integer winding number
$\pi_3(SU(N_f))=\mathbb Z$ of the Goldstone field, a Skyrmion, i.e.\ a
hyperbaryon, carries $U(1)_C$ charge $\kappa$. In the limit $e_C\to0$,
$W_{\rm GW}$ reduces to the baryon-number part of Witten's gauged
Wess--Zumino--Witten term \cite{Witten:1983tw}; the 2-group shows that
its form and coefficient survive gauging, at any coupling.

\emph{Why the unbroken group must be good.} The current
$J_{\rm GW}$ is built from the broken directions only. Restrict the
backgrounds to the unbroken group $H$ and set $U$ to its vacuum value.
$U(1)_C$ invariance, $d\mathcal J=0$, then requires a local current built
from the $H$ backgrounds alone, invariant under $H$, whose divergence is
$\Theta|_H$. No such current exists if $\Theta|_H\neq0$: a
characteristic class $c_2(F_H)$ is not the exterior derivative of any
gauge-invariant three-form. Hence option (a) requires $\Theta|_H=0$; if
$\Theta|_H\neq0$, the missing variation must come from massless charged
fermions, which is option (b). Finally, if the photon is massive, the
Chern--Simons term can be made $U(1)_C$ invariant with a St\"uckelberg
field, and no constraint arises, in agreement with
Table~\ref{tab:phases}.

\emph{Couplings to the electroweak gauge bosons.} When the electroweak
group is gauged, $J_{\rm GW}$ is the gauged current. In the reference
vacuum, the electroweak fields couple vectorially,
$A^L=A^R=g_VV\,T_V$, so the Chern--Simons terms in $\mathcal J$
cancel, and only $J_{\rm GW}$ contributes. Gauge invariance and
conservation fix it to be \cite{Witten:1983tw,Callan:1983nx}
\begin{eqnarray}\nonumber
J^\mu_{\rm GW}&=&\frac{1}{24\pi^2}\,\epsilon^{\mu\nu\rho\sigma}\Bigl\{
\tr\bigl(L^D_\nu L^D_\rho L^D_\sigma\bigr)\Bigr.\\
&&\Bigl.+3i\,g_V\,\partial_\nu\bigl[V_\rho\,\tr\bigl(T_V(L_\sigma+R_\sigma)\bigr)
\bigr]\Bigr\},
\end{eqnarray}
where $L_\mu=U^\dagger\partial_\mu U$, $R_\mu=\partial_\mu U\,U^\dagger$,
and $L^D_\mu$ is the covariant version of $L_\mu$. The second term is a
total derivative and does not change the charge of a Skyrmion. 
Expanding
$U=\exp(2i\pi^aT^a/f)$ to linear order, $L_\sigma+R_\sigma=(4i/f)\,
\partial_\sigma\pi^aT^a$, so that
\begin{equation}
J^\mu_{\rm GW}\supset-\frac{g_V}{2\pi^2f}\,\tr\bigl(T^aT_V\bigr)\,
\widetilde V^{\mu\sigma}\partial_\sigma\pi^a ,
\end{equation}
with $\widetilde V^{\mu\nu}=\tfrac12\epsilon^{\mu\nu\rho\sigma}V_{\rho\sigma}$.
Inserting this into Eq.~\eqref{eq:aJ} and integrating by parts, using
the Bianchi identity $\partial_\sigma\widetilde V^{\mu\sigma}=0$ (up to
non-Abelian terms that give $\pi\,a^C VV$ vertices), gives
Eq.~\eqref{eq:etaaV}. 

\section{A Pati--Salam-like completion of $U(1)_C$}
\label{app:PS}

An illustrative completion embeds
$SU(N_{\rm HC})\times U(1)_C$ in a simple group $SU(N_{\rm HC}+1)$, in
the manner of Pati--Salam, where lepton number is the fourth color of
$SU(4)\supset SU(3)_c\times U(1)_{B-L}$. Here the extra ``color'' is a
hypercolor-singlet \emph{hyperlepton}. It is instructive to go through
the construction step by step, since it shows explicitly how the
ordering~\eqref{eq:scales} is realized (see also Ref.~\cite{Cordova:2022qtz} for applications of higher-group symmetries to ultraviolet completions of the Standard Model).

\emph{(i) Field content.} Each flavor of hyperfermions is promoted to a
fundamental of $SU(N_{\rm HC}+1)$, together with its conjugate partner.
$U(1)_C$ is generated by the traceless matrix
\begin{equation}
T_C=\frac{1}{\sqrt{2N_{\rm HC}(N_{\rm HC}+1)}}\,
\mathrm{diag}(1,\dots,1,-N_{\rm HC}),
\end{equation}
so that each fundamental decomposes as $\mathbf{N_{\rm HC}}_{\,1}\oplus
\mathbf1_{-N_{\rm HC}}$ under $SU(N_{\rm HC})\times U(1)_C$, with charges
in units of $q$: a hyperfermion of charge $1$ and a hyperlepton of
charge $-N_{\rm HC}$. The flavor group $SU(N_f)_L\times SU(N_f)_R$ acts
on both, since they sit in the same multiplet.

\emph{(ii) No 2-group in the ultraviolet.} Because $T_C$ is traceless,
the $U(1)_C$--$SU(N_f)^2$ anomaly vanishes flavor by flavor,
$N_{\rm HC}\cdot1+1\cdot(-N_{\rm HC})=0$. This is a general feature: a
$U(1)$ embedded in a simple gauge group has no mixed anomaly with the
flavor symmetry, so above the unification scale there is no 2-group, as
the emergence inequality requires.

\emph{(iii) Breaking and monopoles.} An adjoint Higgs field $\Phi$ with
$\langle\Phi\rangle\propto T_C$ breaks
$SU(N_{\rm HC}+1)\to SU(N_{\rm HC})\times U(1)_C$ at a scale $M_X$, the
mass of the heavy off-diagonal vector bosons, which carry both hypercolor
and $U(1)_C$ charge. The breaking produces 't~Hooft--Polyakov monopoles
of mass $\sim M_X/\alpha_{\rm HC}$. Below this scale they are absent, so
the magnetic one-form symmetry emerges at $\Lambda_C\sim M_X$.

\emph{(iv) Hyperlepton masses and the emergence of the 2-group.} The
hyperleptons acquire a Dirac mass $M_\ell\lesssim M_X$ from the
$SU(N_{\rm HC}+1)$-symmetric mass terms of step~(vi), which generically
give the hyperfermions a mass of the same order; keeping them light
requires the tuning discussed there. This mass pairs the
left- and right-handed flavor indices and therefore breaks the axial part
of $SU(N_f)_L\times SU(N_f)_R$ explicitly, leaving $SU(N_f)_V$. Below
$M_\ell$ the hyperleptons decouple, and the axial symmetry acting on the
light hyperfermions alone reappears as an accidental symmetry, broken
only by operators suppressed by $M_\ell$. Its mixed anomaly with
$U(1)_C$ is now carried by the hyperfermions alone,
$\kappa=qN_{\rm HC}\neq0$, and the 2-group emerges at
$E_G\sim M_\ell$. The ordering $m_*\ll E_G\sim M_\ell\lesssim\Lambda_C\sim
M_X$ is therefore realized automatically, exactly as
Eq.~\eqref{eq:scales} demands.

\emph{(v) The charge coupling.} At $M_X$ the $U(1)_C$ coupling is fixed
by the normalization of $T_C$,
$e_Cq\simeq g_{\rm HC}/\sqrt{2N_{\rm HC}(N_{\rm HC}+1)}$, i.e.\
$e_Cq\simeq0.2\,g_{\rm HC}$ for $N_{\rm HC}=3$. For a perturbative
$g_{\rm HC}(M_X)\lesssim2$ this gives $e_Cq\lesssim0.4$, and $e_C$
decreases slowly towards the infrared. Unification thus predicts a weak
charge coupling, consistent with the requirement that the Landau pole of
$U(1)_C$ lie far above $m_*$.

\emph{(vi) The price: why the hyperfermions are light.} Nothing in this
completion makes the hyperfermions light and the hyperleptons heavy
automatically. Since both sit in the same $SU(N_{\rm HC}+1)$ multiplet,
two mass terms are allowed. The invariant mass $m\,\tilde\psi\psi$ gives
both the same mass $m$. The Yukawa coupling $y\,\tilde\psi\Phi\psi$ to the
adjoint Higgs gives masses proportional to the eigenvalues of
$\langle\Phi\rangle\propto T_C$, i.e.\ in the ratio $1:(-N_{\rm HC})$.
Absorbing the normalization of $T_C$ into $\langle\Phi\rangle$,
\begin{equation}
m_\psi=m+y\langle\Phi\rangle,\qquad
M_\ell=m-N_{\rm HC}\,y\langle\Phi\rangle .
\end{equation}
Generically both are of order $M_X$. The composite Higgs dynamics needs
light hyperfermions, $m_\psi\lesssim m_*$, while a non-trivial 2-group at
low energies needs heavy hyperleptons: if they were light, they would
cancel the mixed anomaly, and $\Theta$ would vanish at all scales. The
required spectrum is obtained by choosing $m\simeq-y\langle\Phi\rangle$,
which leaves $M_\ell\simeq-(N_{\rm HC}+1)\,y\langle\Phi\rangle$, of order
$M_X$, and requires a cancellation to a precision of order
$m_*/M_\ell$. No symmetry protects it, because the flavor symmetry acts
in the same way on the hyperfermions and hyperleptons above $M_X$.

\bibliography{remedios_2group_4}

\end{document}